\documentclass[10pt,twocolumn,letterpaper]{article}
\usepackage[letterpaper,left=0.75in,right=0.75in,top=0.85in,bottom=0.85in]{geometry}
\usepackage{times,xspace}
\usepackage[dvipsnames]{xcolor}
\usepackage{graphicx,amsmath,amssymb,dsfont,booktabs}
\usepackage[numbers,sort&compress]{natbib}
\usepackage[font=small,labelformat=simple,labelsep=period]{caption}
\usepackage[font=small,subrefformat=parens]{subcaption}
\usepackage[shortlabels,inline]{enumitem}
\usepackage{listings,tcolorbox}
\tcbuselibrary{listings}
\usepackage{multirow}
\usepackage{colortbl}
\usepackage{placeins}
\definecolor{tabhighlight}{RGB}{226, 238, 249}
\newcommand{\ourbench}{\texttt{MEG-Bench}}
\newcommand{\ourmethod}{\texttt{EOI-CoT}}

\usepackage{tabularx}

\definecolor{promptblue}{HTML}{245F9E}
\definecolor{promptbackground}{HTML}{F2F9FE}
\definecolor{reportpurple}{HTML}{5C2DD6}
\usepackage[breaklinks,colorlinks,allcolors=reportpurple]{hyperref}
\makeatletter
\renewcommand{\section}{\@startsection{section}{1}{0pt}{-13pt plus -2pt minus -2pt}{5pt}{\normalfont\large\bfseries\color{reportpurple}}}
\renewcommand{\subsection}{\@startsection{subsection}{2}{0pt}{-10pt plus -2pt minus -1pt}{4pt}{\normalfont\normalsize\bfseries\color{reportpurple}}}
\makeatother
\title{Emotion-o3: Thinking with Emotion Primitives for\\Multimodal Emotion Reasoning}
\author{Bowen Zeng, Sitai Ye, Peipei Song$^{\dagger}$, Beier Zhu$^{\dagger}$, Xun Yang$^{\dagger}$}
\makeatletter
\renewcommand{\maketitle}{%
  \begin{center}
  {\color{reportpurple}\rule{\linewidth}{2.2pt}}\par
  \vspace{6pt}
  {\LARGE\bfseries\color{black}\@title\par}
  \vspace{6pt}
  {\color{reportpurple}\hrule height 0.7pt}
  \vspace{6pt}
  {\large\@author\par}
  \vspace{4pt}
  {\normalsize University of Science and Technology of China\par}
  \vspace{3pt}
  {\small $^{\dagger}$ Corresponding authors\par}
  \end{center}
  \vspace{-10pt}
}
\makeatother
\renewenvironment{abstract}{%
  \begin{tcolorbox}[colback=white,colframe=reportpurple,boxrule=0.5pt,arc=15pt,left=15pt,right=15pt,top=5pt,bottom=5pt]
  {\centering\large\bfseries\color{reportpurple} Abstract\par}\smallskip
  \normalsize\setlength{\parindent}{0pt}
}{\par\projectlink\end{tcolorbox}}
\newcommand*{\projecturl}{https://beierlab.github.io/Emotion-o3/}
\newcommand{\projectlink}{%
  \smallskip
  \ifx\projecturl\empty
    \noindent\footnotesize\strut\par
  \else
    \noindent\footnotesize\strut\textbf{Project page:}~%
    \expandafter\url\expandafter{\projecturl}\par
  \fi
}
\begin{document}
\onecolumn
\maketitle
\begin{abstract}
Multimodal emotion reasoning increasingly relies on textual chain-of-thought to interpret audiovisual cues, yet the lack of explicit spatiotemporal references makes the evidence difficult to verify or revisit. To address this challenge, we propose Thinking with Emotion Primitives, a new reasoning paradigm built on structured audiovisual evidence units, each coupling semantic descriptions with spatiotemporal grounding. This paradigm makes emotion evidence both verifiable and actionable. To support research in this setting, we construct \ourbench~with 2,986 training samples and 309 test samples, all featuring expert-verified emotion primitive annotations. The dataset shows that emotion cues are distributed across time and space, highlighting the need for comprehensive evidence acquisition and integration.
To this end, we introduce Emotion-o3 with an Exploration--Observation--Inference Chain--of--Thought (\ourmethod), progressively transforming global audiovisual exploration into targeted evidence observation and holistic emotion reasoning. Emotion-o3 is initialized on the training split of \ourbench~and further optimized on MER-Caption with GRPO. 
On \ourbench, Emotion-o3-7B demonstrates competitive performance against closed-source commercial MLLMs across temporal grounding, spatial grounding, and evidence faithfulness. It achieves the highest tIoU of 55.1\% and sIoU of 36.0\%, surpassing Gemini-3.8-Flash by 14.6 and 11.4 points, while attaining an average score of 81.43\% across nine multimodal emotion recognition datasets in MER-UniBench.
\end{abstract}

\vspace{15pt}
\begin{minipage}{\textwidth}
  \centering
  \includegraphics[width=\textwidth]{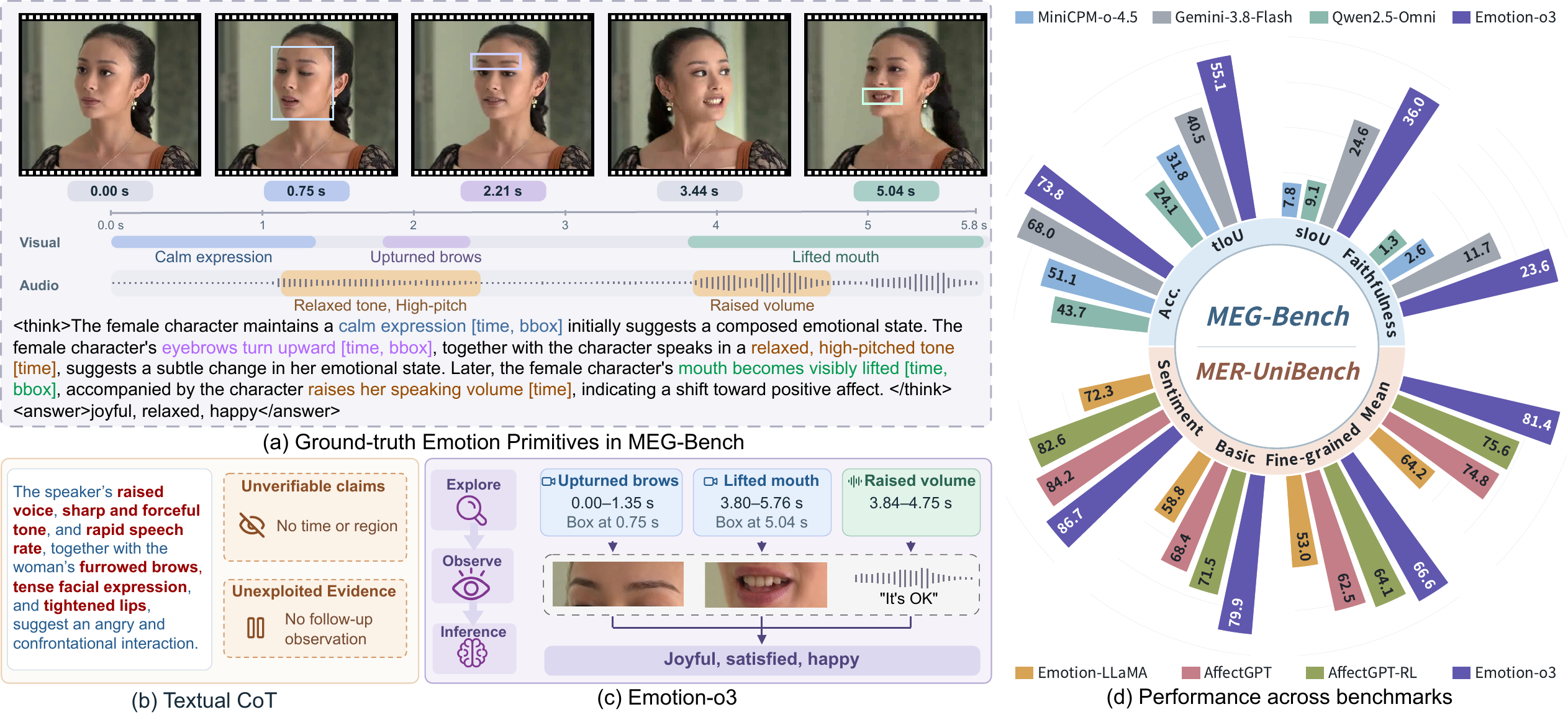}
  \captionof{figure}{Thinking with Emotion Primitives. (a) Ground-truth emotion primitives in MEG-Bench show fine-grained spatiotemporal annotations. (b) Textual CoT describes emotional cues but lacks explicit temporal and spatial grounding, leaving its claims difficult to verify. (c) Emotion-o3 employs \ourmethod~to explore emotion primitives, observe their visual and audio regions, and jointly infer emotions. (d) Performance comparison on \ourbench~and MER-UniBench.}
  \label{fig:teaser}
\end{minipage}

\newgeometry{left=0.8125in,right=0.8125in,top=1in,bottom=1.125in}
\setlength{\columnsep}{0.3125in}
\setlength{\parindent}{1pc}
\setlength{\parskip}{0pt}
\setlength{\dblfloatsep}{20pt plus 2pt minus 2pt}
\setlength{\dbltextfloatsep}{16pt plus 2pt minus 2pt}
\renewcommand{\dbltopfraction}{0.99}
\renewcommand{\dblfloatpagefraction}{0.99}
\twocolumn
\section{Introduction}
\label{sec:intro}

Recent advances in Multimodal Large Language Models (MLLMs)~\cite{xu2025qwen25omni,xu2025qwen3omni} have expanded multimodal emotion recognition beyond fixed categories toward open-vocabulary emotion understanding~\cite{lian2024mer,lian2025affectgpt}. To support this development, several datasets~\cite{cheng2024emotionllama,lian2025affectgpt} provide emotion labels and textual rationales describing facial expressions, body language, vocal characteristics, and other affective cues, enabling Chain-of-Thought (CoT) reasoning~\cite{zhao2025r1omni,lian2026affectgptrl}.

However, as illustrated in Fig.~\ref{fig:teaser} (b), such plain textual reasoning faces two key limitations. (1) \textbf{Unverifiable Claims}: Without explicit spatiotemporal grounding, it is difficult to distinguish plausible but unsupported emotional claims~\cite{han2026oppo}. For example, a model may attribute \textit{angry} to \textit{sharp tone} that is absent from the audio. (2) \textbf{Underutilized Evidence}: Even when models identify relevant cues, textual CoT treats them merely as descriptions without examining audiovisual details that may be critical for emotion inference. For example, overlooking the subtle visual cue \textit{lifted mouth} leads to a misinterpreted emotion.
These limitations raise a question: \textit{How can emotion evidence be made verifiable and actionable during multimodal emotion reasoning?}

Inspired by the Component Process Model~\cite{scherer2009dynamic}, which views emotion as a process involving multiple components, we introduce \textbf{Emotion Primitives} to represent audiovisual emotion cues as structured evidence units. Specifically, visual primitives mark relevant temporal intervals and spatial regions, whereas audio primitives refer to corresponding audio segments. By explicitly grounding textual claims in the original audiovisual input, emotion primitives enable models to verify, revisit, and jointly reason over distributed emotion cues.
To support learning and evaluation with emotion primitives, we first construct \ourbench~with training and test splits. As shown in Fig.~\ref{fig:teaser} (a), each audiovisual sample is paired with emotion labels and grounded emotion primitives, which associate cue descriptions with corresponding temporal intervals and spatial regions.  We organize visual primitives into six categories:  \{$\mathsf{face}$, $\mathsf{brows}$, $\mathsf{gaze}$, $\mathsf{smile}$, $\mathsf{mouth}$, $\mathsf{body}$\}; and audio primitives: \{$\mathsf{rate}$, $\mathsf{pitch}$, $\mathsf{volume}$, $\mathsf{voice\,quality}$, $\mathsf{vocal\,events}$, $\mathsf{affective\,tone}$\}, providing broad coverage of emotion cues. Human experts review all samples and refine the fine-grained annotations as needed.
The training split contains 2,986 samples, providing explicit supervision for evidence-grounded reasoning.
The test split comprises 309 samples for evaluation of spatiotemporal grounding and evidence faithfulness.

% \texttt{MEG-Bench} reveals a phenomenon termed \textbf{Distributed Evidence}: emotion reasoning requires integrating multiple cues distrubuted at different temporal intervals and in different spatial regions. 91.9\% of samples contain multiple evidence units, averaging 4.06 per sample. 32.9\% of evidence pairs are temporally disjoint (tIoU $=0$), while 49.3\% of temporally overlapping visual pairs exhibit low spatial overlap (sIoU $\leq 0.1$).
% Fig.~\ref{fig:teaser}(b) illustrates how interleaved visual reasoning~\cite{zheng2025deepeyes} can miss distributed cues when early local observations guide subsequent tool calls. This motivates exploring the full audiovisual input before retrieving local observations for joint inference.

To actively utilize emotion primitives, we propose \textbf{Emotion-o3} with an \texttt{E}xploration--\texttt{O}bservation--\texttt{I}nference \texttt{C}hain--\texttt{o}f--\texttt{T}hought (\ourmethod). As outlined in Fig.~\ref{fig:teaser} (b), Emotion-o3 connects global audiovisual exploration, targeted evidence observation, and holistic emotion reasoning.
During \emph{Exploration}, the model examines audiovisual input %timestamp-enhanced video and original audio 
to identify emotion primitives and establish an evidence set with explicit temporal and spatial references.
During \emph{Observation}, these references are  converted into targeted visual crops and audio segments, allowing the model to revisit the corresponding evidence.
% guide visual cropping, while the temporal intervals of audio primitives specify waveform segments to retrieve.
During \emph{Inference}, the model jointly interprets the retrieved observations with their evidence descriptions to predict emotion.
%Emotion Primitives thus serve as a shared interface across the three stages, linking each cue to both a perception operation and its resulting observation.
We initialize Emotion-o3 through supervised fine-tuning on the training split of \ourbench~and further optimize the complete \ourmethod~rollout with GRPO~\cite{shao2024deepseekmath}.

As shown in Fig.~\ref{fig:teaser}(d), Emotion-o3 consistently outperforms competing models on both grounding and emotion recognition benchmarks. On \ourbench, it achieves the highest tIoU (55.1\%) and sIoU (36.0\%), surpassing Gemini-3.8-Flash by 14.6 and 11.4 points, respectively. On MER-UniBench, it achieves the highest mean score of 81.4\%. These results highlight the benefits of emotion primitives for reliable evidence grounding and general emotion understanding.
Our contributions are threefold:
\begin{itemize}[leftmargin=*,topsep=3pt,itemsep=2pt,parsep=0pt,partopsep=0pt]
    \item \textbf{Dataset}: We introduce emotion primitives to represent grounded emotion cues and construct \ourbench~with expert-verified annotations for training and evaluation.
    \item  \textbf{Methodology}: We propose Emotion-o3 with \ourmethod, which explores primitives in audiovisual input, retrieves local observations, and finally inference emotions.
    \item \textbf{Performance}: Emotion-o3 outperforms the evaluated baselines in spatiotemporal grounding on \ourbench~and achieves the highest mean score across nine MER-UniBench datasets.
\end{itemize}

\section{Related Work}
\label{sec:related-work}

\noindent \textbf{Multimodal emotion reasoning.}
Recent advances in MLLMs have enabled emotion recognition to move beyond label prediction toward interpretable reasoning over visual, acoustic, and linguistic cues~\cite{lian2025mer,lian2024ov}. Early studies employed supervised fine-tuning to learn emotion reasoning from annotated data~\cite{cheng2024emotionllama,lian2025affectgpt}, while later works leveraged reinforcement learning to explore reasoning strategies and discover  multimodal cues~\cite{zhao2025r1omni,lian2026affectgptrl,han2026merr1,han2026oppo,huang2026nanoemox,peng2026emotionllamav2, wang2026emotionthinker,luo2026unveiling}. Despite these advances, existing approaches primarily focus on optimizing \textit{textual explanations}. In contrast, our work explicitly localizes audiovisual cues and uses their corresponding spatiotemporal regions to aide reasoning.

\noindent \textbf{Grounded reasoning.}
Grounded reasoning seeks to anchor model predictions in explicit spatial and spatiotemporal evidence. Visual grounding approaches represent visual evidence through structured primitives, such as points and bounding boxes, and incorporate them into reasoning trajectories~\cite{lu2026visualprimitives,zhao2025unsupervised,zhao2026nvcot}. Extending this paradigm to videos requires jointly grounding evidence in temporal and spatial dimensions~\cite{meng2026openo3video}. Existing datasets and benchmarks, including Charades-STA~\cite{gao2017tall}, VidSTG~\cite{zhang2020vidstg}, V-STaR~\cite{cheng2026vstar}, and CaST-Bench~\cite{zhang2026castbench}, provide temporal localization, spatiotemporal grounding, and structured evidence-chain annotations. 

Existing grounding benchmarks and methods primarily focus on objects, actions, and events, overlooking emotional expressions. Our \ourbench~ and \ourmethod~ address this gap through spatiotemporally grounded emotion reasoning.

\section{MEG-Bench}
\label{sec:meg-bench}

This section present \ourbench, a dataset for multimodal emotion reasoning with grounded emotion primitives. Specifically, each sample contains audiovisual input $X=(V,A)$, open-vocabulary emotion labels $Y$, and emotion rationale $Z$ with human-verified emotion primitive set $\mathcal{E}$, including visual primitive $e_\mathrm{v}$ and audio primitive $e_\mathrm{a}$:
\begin{equation}
e_\mathrm{v} = (d,[t_{\mathrm{start}},t_{\mathrm{end}}],t_{\mathrm{key}},\mathbf{b}),
\ 
e_\mathrm{a} = (d,[t_{\mathrm{start}},t_{\mathrm{end}}]),
\label{eq:primitive}
\end{equation}
where $d$ denotes the visual or acoustic cue description, and $[t_{\mathrm{start}},t_{\mathrm{end}}]$ denotes the temporal interval. 
For visual evidence, we additionally annotate a key timestamp $t_\mathrm{key}$ and its corresponding bounding box $\mathbf{b}=(x,y,w,h)$ for spatial grounding. 
We next describe the dataset construction, dataset statistics, and evaluation protocol, with further details provided in \S\ref{app:data-prompts}.

\subsection{Dataset Construction}
\label{sec:meg-data-construction}

\noindent\textbf{Sample curation and primitive extraction.}
We curate samples from MER-Caption+~\cite{lian2025affectgpt} and OV-MERD+~\cite{lian2025affectgpt} to construct the training and test splits of \ourbench, containing 2,986 and 309 samples, respectively. For each sample, we extract audiovisual cues from original emotion rationale and separate them into visual and audio descriptions. 

\noindent\textbf{Visual grounding.}
We use facial action analysis and landmark detection to establish temporal and spatial grounding for visual primitives.
Py-Feat~\cite{cheong2021pyfeat} extracts facial action units (AUs) to propose temporal intervals for $\mathsf{face}$, $\mathsf{brows}$, $\mathsf{smile}$, and $\mathsf{mouth}$ cues. Qwen3-VL~\cite{bai2025qwen3vl} temporally localizes $\mathsf{body}$ actions. MediaPipe~\cite{lugaresi2019mediapipe} facial landmarks provide spatial regions for facial and $\mathsf{gaze}$ cues, while pose and hand landmarks provide regions for $\mathsf{body}$ cues. 

\noindent\textbf{Audio grounding.}
We use openSMILE~\cite{eyben2010opensmile} to propose intervals for $\mathsf{rate}$, $\mathsf{pitch}$, $\mathsf{volume}$, and pause cues. Annotators localize cues without feature-based proposals by listening to the audio, using word-level timestamps from Qwen3-ASR~\cite{shi2026qwen3asr} to refine speech-related boundaries.

\noindent\textbf{Human verification.}
Six human annotators manually inspect every sample in both splits of \ourbench. They verify the semantic validity, the accuracy of temporal intervals, and the spatial alignment of bounding boxes. Inaccurate descriptions and localization boundaries are manually corrected to ensure the reliability of the final annotations.

\subsection{Dataset Statistics}
\label{sec:meg-statistics}

\begin{figure}[!t]
  \centering
  \includegraphics[width=\columnwidth]{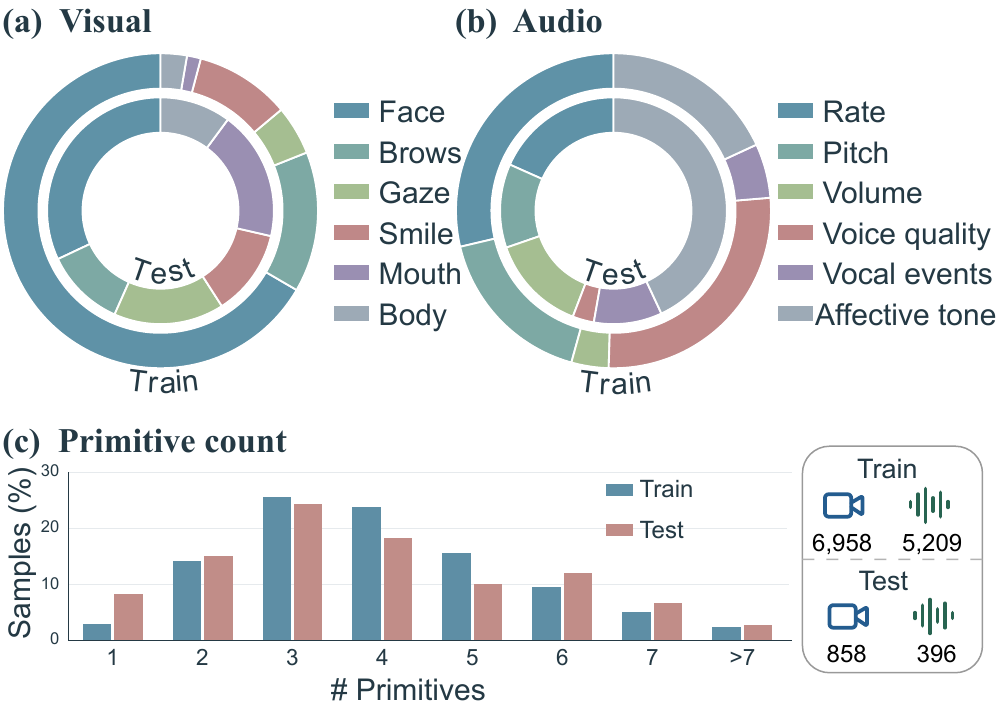}
  \caption{Primitive categories and counts in \ourbench.}
  \label{fig:dataset-overview}
\end{figure}

\noindent\textbf{Emotion primitive categories.}
\ourbench~covers six categories each of visual and audio emotion cues, as shown in Fig.~\ref{fig:dataset-overview}(a,b). The visual categories include \{$\mathsf{face}$, $\mathsf{brows}$, $\mathsf{gaze}$, $\mathsf{smile}$, $\mathsf{mouth}$, $\mathsf{body}$\}, spanning facial expressions and body behaviors. The audio categories include \{$\mathsf{rate}$, $\mathsf{pitch}$, $\mathsf{volume}$, $\mathsf{voice\,quality}$, $\mathsf{vocal\,events}$, $\mathsf{affective\,tone}$\}, capturing acoustic variations and affective vocal expressions. 

\noindent\textbf{Emotion primitive statistics.}
Fig.~\ref{fig:dataset-overview}(c) shows the distribution of primitive counts. The training split contains 12,167 emotion primitives, including 6,958 visual and 5,209 audio primitives, while the test split contains 1,254 primitives, including 858 visual and 396 audio primitives. The average number of primitives per sample is 4.07 and 4.06 for the training and test splits, respectively, with three being the most frequent count in both splits. The count distributions are consistent across the training and testing splits.

\begin{table*}[t]
  \centering
  \caption{Comparison of emotion datasets. \ourbench~provides spatiotemporally grounded audiovisual cues.}
  \label{tab:benchmark-comparison}
  \definecolor{BenchGroupBlue}{RGB}{235,243,250}
  \definecolor{BenchGroupGreen}{RGB}{241,247,232}
  \definecolor{BenchOursYellow}{RGB}{255,253,229}
  \newcommand{\benchyes}{\textcolor{green!60!black}{$\checkmark$}}
  \newcommand{\benchno}{\textcolor{red}{$\times$}}
  \rmfamily\fontsize{9}{11}\selectfont
  \setlength{\tabcolsep}{2.8pt}
  \renewcommand{\arraystretch}{1.0}
  \begin{tabularx}{\textwidth}{@{}p{0.21\textwidth}*{8}{>{\centering\arraybackslash}X}@{}}
    \toprule
    \multirow{2}{*}{\textbf{Dataset}} & \multirow{2}{*}{\textbf{Usage}} & \multicolumn{2}{c}{\textbf{Modality}} & \multicolumn{2}{c}{\textbf{Grounding}} & \multirow{2}{*}{\textbf{Faithful}} & \multirow{2}{*}{\textbf{\#Samples}} & \multirow{2}{*}{\textbf{\#Emotions}} \\
    \cmidrule(lr){3-4}\cmidrule(lr){5-6}
    & & \textbf{Video} & \textbf{Audio} & \textbf{Temporal} & \textbf{Spatial} & & & \\
    \midrule
    \rowcolor{white}
    MERR-Coarse~\cite{cheng2024emotionllama} & Train & \benchyes & \benchyes & \benchno & \benchno & \benchno & 28,618 & 113 \\
    MERR-Fine~\cite{cheng2024emotionllama} & Train & \benchyes & \benchyes & \benchno & \benchno & \benchno & 4,487 & 484 \\
    MER-Caption+~\cite{lian2025affectgpt} & Train & \benchyes & \benchyes & \benchno & \benchno & \benchno & 31,327 & 1,972 \\
    OV-MERD+~\cite{lian2025affectgpt} & Test & \benchyes & \benchyes & \benchno & \benchno & \benchno & 532 & 236 \\
    VQAU-Bench~\cite{zhang2026affectseek} & Test & \benchyes & \benchyes & \benchyes & \benchno & \benchno & 2,976 & 13 \\
    DAR~\cite{zhang2026dar} & Test & \benchyes & \benchno & \benchyes & \benchno & \benchno & 1,441 & 27 \\
    % \midrule
    \rowcolor{tabhighlight}
    \textbf{\texttt{MEG-Bench-Train}} & Train & \benchyes & \benchyes & \benchyes & \benchyes & \benchyes & 2,986 & 1,005 \\
    \rowcolor{tabhighlight}
    \textbf{\texttt{MEG-Bench-Test}} & Test & \benchyes & \benchyes & \benchyes & \benchyes & \benchyes & 309 & 244 \\
    \bottomrule
  \end{tabularx}
\end{table*}

\noindent\textbf{Comparison with existing datasets.}
Table~\ref{tab:benchmark-comparison} compares modality
support, grounding annotations, faithfulness evaluation,
and dataset scale. MERR-Coarse~\cite{cheng2024emotionllama}, MERR-Fine~\cite{cheng2024emotionllama}, MER-Caption+~\cite{lian2025affectgpt},
and OV-MERD+~\cite{lian2025affectgpt} support audiovisual emotion understanding
without explicit spatiotemporal grounding. VQAU-Bench~\cite{zhang2026affectseek} temporally localizes query-relevant affective moments in long videos, while DAR~\cite{zhang2026dar} segments videos into event-aligned intervals associated with viewer affective shifts. Neither provides cue-level spatiotemporal grounding of individual audiovisual evidence. In contrast, \ourbench~supports video-audio emotion understanding with fine-grained spatiotemporal annotations of emotion evidence.

\subsection{Evaluation Protocol}
\label{sec:meg-evaluation}

\ourbench~ evaluates emotion reasoning and its supporting primitives through three aspects: answer accuracy, primitive grounding, and spatiotemporal faithfulness.

\noindent\textbf{Answer accuracy.}
Following MER-UniBench~\cite{lian2025affectgpt}, we map predicted and ground-truth emotion labels to five emotion wheels. For sample $n$, let $r_n$ be the mean label-set recall over wheels.  Let $N$ denote the number of test samples.  The correctly answered subset is defined as $\mathcal S_{\mathrm{true}}=\{n|r_n>\tau_{\mathrm{ans}}\}$, where $\tau_{\mathrm{ans}}=0.6$. Answer accuracy is computed as $\mathrm{Acc.}=\frac{|\mathcal S_{\mathrm{true}}|}{N}$.

\noindent\textbf{Spatiotemporal grounding.}
To evaluate the localization accuracy of emotion evidence, we first establish a matching between predicted and ground-truth primitives. Following the common protocols in detection and grounding~\cite{carion2020detr,kamath2021mdetr,gao2022classification,lei2021detecting,de2023unbalanced}, we adopt the Hungarian algorithm to obtain an optimal bipartite matching.
%我们首先找到 model predicted evidence 和GT的 evidence 的对应关系
% We use commonly used hunarigan algo used in detection and clustering  
We compute pairwise semantic similarities $s_{ij}$ between predicted and ground-truth primitive descriptions using Qwen3-Embedding-0.6B~\cite{zhang2025qwenembedding} with last-token pooling, and define the matching cost as $1-s_{ij}$.
% To accommodate unmatched predictions, we augment the cost matrix with $N_p$ dummy columns, each assigned a fixed cost $\lambda$:
% \begin{equation}
% \widetilde C_{ij}=
% \begin{cases}
% 1-s_{ij}, & j\leq N_{\mathrm{gt}},\\
% \lambda, & j>N_{\mathrm{gt}}.
% \end{cases}
% \label{eq:matching-cost}
% \end{equation}
% The optimal bipartite matching is obtained by minimizing the total matching cost:
% \begin{equation}
% \hat\sigma=
% \operatorname*{arg\,min}_{\sigma}
% \sum_{i=1}^{N_p}
% \widetilde C_{i,\sigma(i)},
% \label{eq:hungarian-matching}
% \end{equation}

For samples in $\mathcal S_\mathrm{true}$, temporal IoU (tIoU) and spatial IoU (sIoU) measure the overlap between matched temporal intervals and bounding boxes, respectively. We report their mean values and localization recalls (tR and sR) at thresholds $\gamma\in\{0.1,0.5\}$:
\begin{equation}
\mathrm{tR}@\gamma
=\frac{\sum_{t\in\mathcal I_t}\mathds{1}[t\geq\gamma]}{|\mathcal I_t|},
\quad
\mathrm{sR}@\gamma
=\frac{\sum_{s\in\mathcal I_s}\mathds{1}[s\geq\gamma]}{|\mathcal I_s|},
\label{eq:grounding-rates}
\end{equation}
where $\mathcal I_t$ and $\mathcal I_s$ are the sets of temporal and spatial IoUs over matched primitives.

\noindent\textbf{Spatiotemporal faithfulness.}
Spatiotemporal faithfulness measures the proportion of samples with correct emotion predictions and accurately grounded supporting evidence in both time and space~\cite{zhang2026castbench}. Let $\bar t_n$ and $\bar s_n$ be the sample-level mean temporal and spatial IoUs computed using the grounding rules above. We define
\begin{equation}
 \mathcal{F}=\frac{
 \sum_{n \in\mathcal S_{\mathrm{true}} }\mathds{1}[\,\bar t_n>\tau_{\mathrm{t}},\,\bar s_n>\tau_{\mathrm{s}}]
 }{N}.
 \label{eq:faithfulness}
\end{equation}
where $\tau_{\mathrm{t}}=0.5$ and $\tau_{\mathrm{s}}=0.1$ are the temporal and spatial grounding thresholds.

\section{Methods}
\label{sec:methods}

\begin{figure*}[!t]
  \centering
  \includegraphics[width=\textwidth]{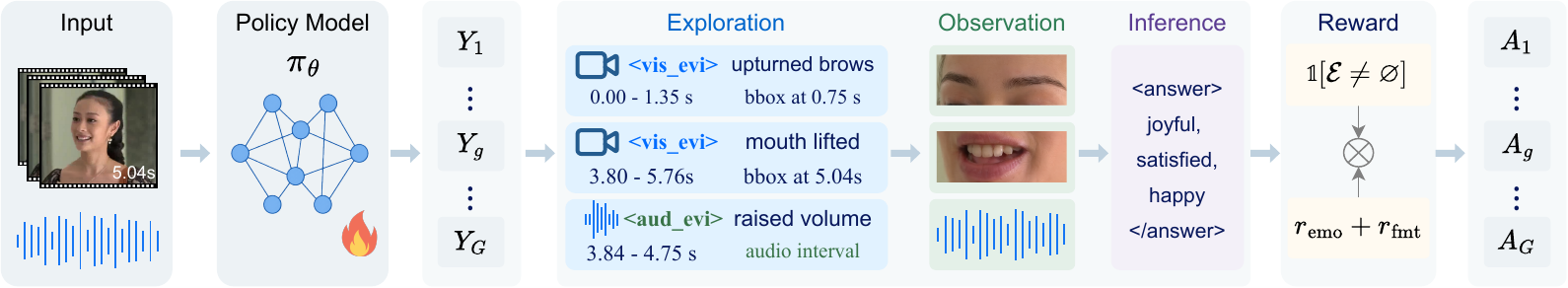}
  \caption{Overview of Emotion-o3. Each \ourmethod~rollout explores the full audiovisual input to generate emotion primitives, acquires local visual and audio observations at their predicted locations, and integrates these observations with the descriptions to infer emotion. GRPO optimizes groups of complete rollouts using outcome and format rewards gated by valid primtive acquisition.}
  \label{fig:method}
\end{figure*}

As shown in Fig.~\ref{fig:method}, Emotion-o3 employs
\ourmethod~to organize
multimodal emotion reasoning into three stages: \emph{(1) Exploration} identifies
emotion cues and their grounding from the full audiovisual
input;  \emph{(2) Observation} acquires the corresponding video crop or audio segment; and \emph{(3) Inference} jointly interprets the
cue descriptions and observations to predict emotions.
We first detail the three stages of \ourmethod~(\S\ref{sec:eoi-cot}), followed by SFT on the training split of \ourbench~(\S\ref{sec:sft}) and GRPO optimization (\S\ref{sec:grpo}).

\subsection{Exploration-Observation-Inference CoT}\label{sec:eoi-cot}

Given an audiovisual input \(X=(V,A)\), the model aims to generate a rationale \(Z\) grounded with emotion
primitives \(\mathcal{E}\) and predict
open-vocabulary emotion labels \(Y\).  
To facilitate temporal grounding, we overlay timestamps onto each video frame in $V$, enabling the model to identify the temporal locations of visual cues~\cite{zhang2026timelens,wu2025numberit}.

\noindent\textbf{Exploration.}
Conditioned on the video $V$, audio $A$, and instruction $q$, the policy model generates an exploration sequence that interleaves textual reasoning with visual and audio emotion primitives:
\begin{equation}
s^{\mathrm E} \sim \pi_{\theta}(\cdot\mid V,A,q).
\label{eq:exploration}
\end{equation}
At step $t$, the exploration state is defined as
\begin{equation}
s_t^{\mathrm E}
=\{(z_0,e_0),\ldots,(z_t,e_t)\}
=\{Z_{\leq t};\mathcal{E}_{\leq t}\},
\end{equation}
where $Z_{\leq t}$ and $\mathcal{E}_{\leq t}$ denote the accumulated reasoning text and emotion primitives, respectively, with each $e_i\in\{e_{\mathrm v},e_{\mathrm a}\}$ defined in Eq.~\ref{eq:primitive}.

\noindent\textbf{Observation.}
Given the primitive set $\mathcal{E}$ from exploration, we retrieve local audiovisual observations using the predicted spatiotemporal locations:
\begin{equation}
o_{\mathrm v}=\operatorname{Crop}_{\mathrm v}(V;t_{\mathrm{key}},\mathbf{b}),
\quad 
o_{\mathrm a}=\operatorname{Crop}_{\mathrm a}(A;t_{\mathrm{start}},t_{\mathrm{end}}).
\label{eq:primitive-crop}
\end{equation}
Here, each visual primitive specifies a key timestamp $t_{\mathrm{key}}$ and bounding box $\mathbf{b}$, while each audio primitive specifies a temporal interval $[t_{\mathrm{start}},t_{\mathrm{end}}]$.
We pair each observation $o_i\in\{o_{\mathrm v},o_{\mathrm a}\}$ with its cue description $d_i$ to form the observation state:
\begin{equation}
s_t^{\mathrm O}
=\{(d_0,o_0),\ldots,(d_t,o_t)\}
=\{D_{\leq t};O_{\leq t}\},
\end{equation}
where $D_{\leq t}$ and $O_{\leq t}$ denote the accumulated descriptions and observations, respectively.

\noindent\textbf{Inference.}
Given the observation state $s^{\mathrm O}$, the policy model jointly reasons over the primitive descriptions and local audiovisual observations to predict open-vocabulary emotion labels, without accessing the original input $X=(V,A)$:
\begin{equation}
Y\sim\pi_{\theta}(\cdot\mid s^{\mathrm O},q).
\label{eq:integration}
\end{equation}
At each step $t$, the inference state is defined as
\begin{equation}
s_t^{\mathrm I}=\{y_0,\ldots,y_t\}=Y_{\leq t},
\end{equation}
where each $y_i$ denotes a predicted emotion label.

\begin{table*}[!t]
  \centering
  \definecolor{tabsectionbg}{RGB}{242,244,248}
  \captionsetup{skip=6pt}
  \caption{Answer accuracy, grounding and faithfulness on \ourbench. Emotion-o3 leads in spatial grounding and spatiotemporal faithfulness. Scores are percentages. \textbf{Bold} and \underline{underline} mark the best and second-best scores, respectively.}
  \label{tab:grounding-faithfulness}
  \rmfamily\fontsize{9}{11}\selectfont
  \setlength{\tabcolsep}{2.8pt}
  \renewcommand{\arraystretch}{1.0}
  \begin{tabularx}{\textwidth}{@{}lcc*{6}{>{\centering\arraybackslash}X}>{\centering\arraybackslash}p{0.13\textwidth}@{}}
    \toprule
    \multirow{2}{*}{Model} & \multirow{2}{*}{Params} & \multirow{2}{*}{Acc.} & \multicolumn{3}{c}{Temporal Grounding} & \multicolumn{3}{c}{Spatial Grounding} & \multirow{2}{*}{\shortstack{Spatiotemporal\\Faithfulness}} \\
    \cmidrule(lr){4-6}\cmidrule(lr){7-9}
    & & & Mean tIoU & tR@0.1 & tR@0.5 & Mean sIoU & sR@0.1 & sR@0.5 & \\
    \midrule
    \rowcolor{tabsectionbg}
    \multicolumn{10}{c}{\textit{Closed-source models}} \\
    % \midrule
    \rowcolor{white}
    Qwen3.8-Omni-Flash~\cite{alibaba2026qwen38omni} & --- & 68.28 & 54.72 & 90.33 & \underline{51.36} & 14.08 & 44.02 & 3.26 & 15.53 \\
    Qwen3.5-Omni-Plus~\cite{qwen2026qwen35omni} & --- & 65.70 & 44.71 & 80.47 & 41.11 & 13.79 & 45.93 & 1.44 & 12.62 \\
    Gemini-3.8-Flash~\cite{google2026gemini38} & --- & 67.96 & 40.48 & 78.52 & 34.32 & 24.62 & \underline{62.09} & 18.01 & 11.65 \\
    Gemini-4-Argon~\cite{google2026gemini4} & --- & \textbf{75.73} & 42.63 & 75.83 & 40.22 & 21.73 & 59.60 & 13.25 & 21.36 \\
    \midrule
    \rowcolor{tabsectionbg}
    \multicolumn{10}{c}{\textit{Open-source models}} \\
    % \midrule
    \rowcolor{white}
    Qwen2.5-Omni~\cite{xu2025qwen25omni} & 3B & 23.95 & 26.07 & 60.45 & 16.95 & 8.41 & 31.76 & 0.00 & 0.65 \\
    Qwen2.5-Omni~\cite{xu2025qwen25omni} & 7B & 43.69 & 24.06 & 56.90 & 18.86 & 9.06 & 30.53 & 0.00 & 1.29 \\
    Qwen3-Omni~\cite{xu2025qwen3omni} & 30B & 63.43 & 52.54 & \textbf{94.59} & 48.73 & 11.45 & 44.09 & 0.45 & 15.86 \\
    Open-o3-Video~\cite{meng2026openo3video} & 7B & 48.87 & 24.93 & 68.39 & 15.52 & 10.23 & 41.01 & 0.72 & 3.24 \\
    MiniCPM-o-4.5~\cite{openbmb2026minicpmo45} & 9B & 51.13 & 31.79 & 56.94 & 27.27 & 7.83 & 29.10 & 2.24 & 2.59 \\
    % \midrule
    \rowcolor{tabhighlight}
    \textbf{Emotion-o3} & 3B & 67.31 & \textbf{55.75} & \underline{94.10} & 49.43 & \underline{30.59} & \textbf{63.35} & \underline{31.87} & \textbf{25.57} \\
    \rowcolor{tabhighlight}
    \textbf{Emotion-o3} & 7B & \underline{73.79} & \underline{55.14} & 89.22 & \textbf{52.63} & \textbf{36.03} & 60.45 & \textbf{42.37} & \underline{23.62} \\
    \bottomrule
  \end{tabularx}
\end{table*}

\begin{figure*}[!t]
\centering
\begin{minipage}[t]{0.48\textwidth}
\vspace{0pt}
\centering
  \includegraphics[width=\linewidth]{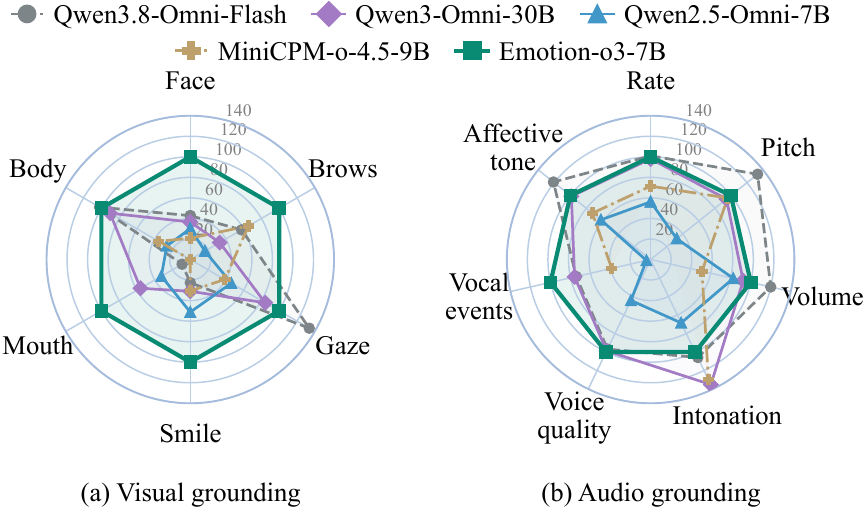}
  \caption{Category-wise performance on \texttt{MEG-Bench}. Scores are normalized to Emotion-o3-7B within each category.}
  \label{fig:grounding-radars}
\end{minipage}\hfill
\begin{minipage}[t]{0.48\textwidth}
\vspace{0pt}
\centering
\includegraphics[width=\linewidth]{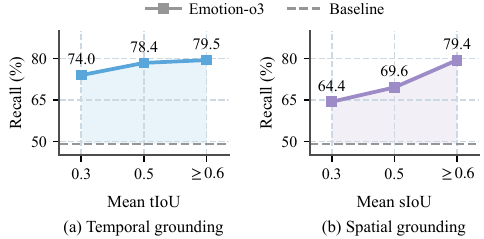}
  \caption{Emotion prediction recall at different grounding performance levels, measured by (a) mean tIoU, and (b) mean sIoU. Higher grounding performance is associated with more accurate emotion prediction.}
  \label{fig:evidence-quality}
\end{minipage}
\end{figure*}

\subsection{\ourmethod~for Supervised Fine-Tuning}\label{sec:sft}

We initialize Emotion-o3 through supervised fine-tuning on the training split of \ourbench. Within the rationale, visual and audio emotion primitives are serialized inline using the \texttt{<vis\_evi>} and \texttt{<aud\_evi>} tags, respectively.
This cold-start stage equips the model with basic spatiotemporal grounding and structured reasoning capabilities, and stabilizing subsequent reinforcement learning.

\subsection{\ourmethod~for Reinforcement Learning}
\label{sec:grpo}

Temporal interval and bounding-box annotations for SFT are costly and often unavailable at scale.  We therefore use emotion labels alone for RL, relying on the final-answer reward to provide task-level supervision without requiring spatiotemporal annotations. Each rollout receives
\begin{equation}
 R=\mathds{1}[\mathcal{E} \neq \varnothing] \cdot
 \left(r_{\mathrm{emo}}+r_{\mathrm{fmt}}\right),
 \label{eq:reward}
\end{equation}
where $r_{\mathrm{emo}}$ averages F1 across five emotion-wheel mappings, and $r_{\mathrm{fmt}}$ denotes the format reward. The indicator $\mathbf{1}[\mathcal{E} \neq \varnothing]$ requires at least one emotion primitive yielding a usable local observation. We optimize \ourmethod~rollouts with GRPO~\cite{shao2024deepseekmath}.
For $G$ rollouts per input, we compute $A_i=\frac{R_i-\mu}{\sigma}$ and maximize
\begin{equation}
\begin{aligned}
\mathcal{J}(\theta)
=&\frac{1}{G}\sum_{i=1}^{G}
\min\Big(
r_i A_i,\,
\operatorname{clip}(r_i,1-\epsilon,1+\epsilon)A_i
\Big)\\
&-\beta D_{\mathrm{KL}}(\pi_\theta\|\pi_{\mathrm{ref}}),
\end{aligned}
\label{eq:grpo}
\end{equation}
where $r_i$ is the importance ratio, and $\beta$ controls the KL regularization strength.

\section{Experiments}
\label{sec:experiments}

\subsection{Experimental Setup}
\noindent\textbf{Benchmarks and metrics.}
We evaluate temporal and spatial grounding and faithfulness on the test split of \ourbench~(Sec.~\ref{sec:meg-bench}). On MER-UniBench~\cite{lian2025affectgpt}, we report \textit{weighted-average F1 (WAF)} for sentiment analysis on MOSI~\cite{zadeh2016mosi}, MOSEI~\cite{zadeh2018mosei}, SIMS~\cite{yu2020sims}, and SIMSv2~\cite{liu2022simsv2}, \textit{hit rate} for basic emotion recognition on MER23~\cite{lian2023mer}, MER24~\cite{lian2024mer}, MELD~\cite{poria2019meld}, and IEMOCAP~\cite{busso2008iemocap}, and \textit{emotion-wheel F1 (EW-F1)} for fine-grained emotion recognition on OV-MERD+. Task definitions and metric details are provided in \S\ref{app:emotion-tasks}.

\noindent \textbf{Implementation details.} We initialize on Qwen2.5-Omni-3B and 7B~\cite{xu2025qwen25omni}. SFT uses the training split of \ourbench~for two epochs with a learning rate of $2\times10^{-5}$ and batch size of 16. GRPO uses the remaining MER-Caption+ samples, four responses per prompt, 16 rollouts per update, and a learning rate of $2\times10^{-6}$. The KL coefficient is set to 0.04. We use four NVIDIA A800 GPUs. Additional details are provided in \S\ref{app:implementation-details}.

\subsection{Results on \ourbench}
\label{sec:results-meg-bench}
% Queue ablation tables and the qualitative figure for the following page.

% \noindent\textbf{Grounding and faithfulness on \texttt{MEG-Bench}.}
% (1) Visual localization remains a bottleneck for the evaluated baselines. In Table~\ref{tab:grounding-faithfulness}, the best baseline reaches 54.72\% mean tIoU, whereas mean sIoU peaks at 24.62\%. Open-o3-Video~\cite{meng2026openo3video}, trained for video reasoning with explicit spatiotemporal supervision, obtains 24.93\% mean tIoU and 10.23\% mean sIoU, indicating that grounded video training does not necessarily transfer to precise emotion-cue localization. (2) Emotion-o3 improves spatial grounding and faithfulness while remaining competitive in temporal grounding. Its 3B and 7B variants achieve 55.75\% and 55.14\% mean tIoU, both slightly exceeding the strongest baseline. The 7B model reaches 36.03\% mean sIoU and 42.37\% sR@0.5, compared with baseline bests of 24.62\% and 18.01\%. Faithful increases to 25.57\% and 23.62\% for the two variants, against 21.36\% for Gemini-4-Argon. These results show improvements in localization precision and spatiotemporal faithfulness.

\noindent\textbf{Grounding and faithfulness.}
Existing models exhibit substantial limitations in emotion-cue grounding, particularly in the spatial dimension as shown in Table~\ref{tab:grounding-faithfulness}. Although Qwen3.8-Omni-Flash achieves 54.72\% mean tIoU, the best baseline mean sIoU is only 24.62\%, with sR@0.5 reaching just 18.01\%. This gap highlights the difficulty of precisely localizing visual emotion cues beyond identifying relevant temporal segments. Emotion-o3 achieves strong grounding across both temporal and spatial dimensions. Emotion-o3-3B and 7B  reach 55.75\% and 55.14\% mean tIoU, respectively, surpassing the best baseline, while Emotion-o3-7B substantially improves mean sIoU to 36.03\% and sR@0.5 to 42.37\%. These localization gains are accompanied by higher Spatiotemporal Faithfulness, reaching 25.57\% and 23.62\%, respectively. Overall, these results demonstrate that Emotion-o3 advances both fine-grained grounding and the reliability of emotion reasoning.

\noindent\textbf{Grounding performance across categories.} Fig.~\ref{fig:grounding-radars} shows that Emotion-o3-7B achieves broad improvements in visual grounding across different cue categories, with particularly pronounced gains in $\mathsf{mouth}$, $\mathsf{smile}$, and $\mathsf{brows}$ cues, while achieving performance comparable to Qwen3.8-Omni-Flash on $\mathsf{gaze}$. For audio grounding, Emotion-o3-7B performs particularly well on speech $\mathsf{rate}$ and $\mathsf{voice \,quality}$, while achieving performance comparable to Qwen3.8-Omni-Flash  on $\mathsf{pitch}$ and $\mathsf{affective\, tone}$. Overall, these results demonstrate that Emotion-o3-7B achieves strong grounding performance across diverse audiovisual evidence categories.

\noindent\textbf{Grounding quality and emotion prediction.}
We investigate the relationship between evidence grounding quality and downstream emotion prediction. Fig.~\ref{fig:evidence-quality} reports the average emotion recall across samples grouped by mean tIoU and mean sIoU, respectively. Emotion-o3 achieves progressively higher recall as grounding quality improves, increasing from 74.0\% to 79.5\% across temporal grounding bins and from 64.4\% to 79.4\% across spatial grounding bins. Emotion-o3 consistently outperforms the baseline, which does not use emotion primitives. These results suggest that more accurately grounded emotion evidence is associated with better downstream emotion prediction.

\begin{table*}[!t]
  \centering
  \captionsetup{skip=6pt}
  \caption{Main results on MER-UniBench. Emotion-o3-7B achieves the highest mean score (81.43\%). \textbf{Bold} and \underline{underline} mark first and second place, respectively. $\dagger$ marks reproduced results.}
  \label{tab:mer-unibench}
  \rmfamily\fontsize{9}{11}\selectfont
  \setlength{\tabcolsep}{2pt}
  \renewcommand{\arraystretch}{1.0}
  \begin{tabularx}{\textwidth}{@{}lc*{7}{>{\centering\arraybackslash}X}>{\centering\arraybackslash}p{0.085\textwidth}>{\centering\arraybackslash}p{0.105\textwidth}>{\centering\arraybackslash}X@{}}
    \toprule
    \multirow{2}{*}{Model}  & \multirow{2}{*}{Params} & \multicolumn{4}{c}{Sentiment Analysis} & \multicolumn{4}{c}{Basic Emotion Recognition} & Fine-grained & \multirow{2}{*}{Mean} \\
    \cmidrule(lr){3-6}\cmidrule(lr){7-10}\cmidrule(lr){11-11}
    & & MOSI & MOSEI & SIMS & SIMSv2 & MER23 & MER24 & MELD & IEMOCAP & OV-MERD+ & \\
    \midrule

    \rowcolor{white}
    Qwen-Audio~\cite{chu2023qwenaudio} & 7B & 70.09 & 46.90 & 70.73 & 65.26 & 41.85 & 31.61 & 49.09 & 35.47 & 32.36 & 49.26 \\
    SALMONN~\cite{tang2023salmonn} & 7B & 81.00 & 67.03 & 68.69 & 65.93 & 55.53 & 45.38 & 45.62 & 46.84 & 45.00 & 57.89 \\
    VideoChat2~\cite{li2023mvbench} & 7B & 66.84 & 54.32 & 69.49 & 70.66 & 33.67 & 54.50 & 36.64 & 48.70 & 39.21 & 52.67 \\
    LLaMA-VID~\cite{li2023llamavid} & 7B & 61.78 & 63.89 & 69.35 & 67.48 & 50.72 & 57.60 & 42.75 & 46.02 & 45.01 & 56.07 \\
    Chat-UniVi~\cite{jin2023chatunivi} & 7B & 54.53 & 63.18 & 68.15 & 66.36 & 57.62 & 65.67 & 45.61 & 52.37 & 48.00 & 57.94 \\
    mPLUG-Owl~\cite{ye2023mplugowl} & 7B & 72.40 & 72.91 & 72.13 & 75.00 & 56.86 & 59.89 & 49.11 & 55.54 & 48.18 & 62.45 \\
    PandaGPT~\cite{su2023pandagpt} & 7B & 61.92 & 67.61 & 68.38 & 67.23 & 40.21 & 51.89 & 37.88 & 44.04 & 37.12 & 52.92 \\
    R1-Omni~\cite{zhao2025r1omni} & 0.5B & 58.02 & 56.48 & 71.82 & 68.58 & 64.17 & 67.43 & 43.20 & 51.58 & 55.24 & 59.61 \\
    Nano-EmoX~\cite{huang2026nanoemox} & 2.2B & 76.82 & 79.81 & 86.25 & 84.76 & 79.09 & 77.94 & 56.55 & 60.12 & 64.75 & 74.01 \\
    Emotion-LLaMA~\cite{cheng2024emotionllama} & 7B & 66.13 & 67.66 & 78.32 & 77.23 & 59.38 & 73.62 & 46.76 & 55.47 & 52.97 & 64.17 \\
    AffectGPT~\cite{lian2025affectgpt} & 7B & 81.30 & 80.90 & \textbf{88.49} & 86.18 & 78.54 & 78.80 & 55.65 & 60.54 & 62.52 & 74.77 \\
    AffectGPT-RL~\cite{lian2026affectgptrl} & 7B & 79.65 & 80.18 & 87.26 & 85.75 & \underline{84.51} & \textbf{93.13} & \textbf{66.71} & 74.26 & \textbf{68.39} & \underline{79.98} \\
    AffectGPT $^{\dagger}$~\cite{lian2025affectgpt} & 7B & 78.30 & 78.51 & 85.28 & 85.31 & 73.69 & 76.90 & 52.09 & 57.74 & 59.89 & 71.96 \\
    AffectGPT-RL$^{\dagger}$~\cite{lian2026affectgptrl} & 7B & 80.29 & 80.64 & 85.70 & 83.75 & 81.88 & 80.89 & 57.53 & 65.71 & 64.08 & 75.60 \\
    Emotion-LLaMA v2~\cite{peng2026emotionllamav2} & 7B & \underline{86.96} & \textbf{86.15} & 86.35 & \underline{87.42} & 76.72 & 86.90 & 48.61 & \textbf{83.60} & 64.00 & 78.52 \\
    % \midrule
    \rowcolor{tabhighlight}
    \textbf{Emotion-o3} & 3B & 85.71 & \underline{84.72} & 86.46 & 84.68 & 83.60 & 90.32 & 60.87 & 75.19 & 65.01 & 79.62 \\
    \rowcolor{tabhighlight}
    \textbf{Emotion-o3 } & 7B & \textbf{87.25} & 83.64 & \underline{88.37} & \textbf{87.59} & \textbf{87.94} & \underline{91.52} & \underline{62.12} & \underline{77.85} & \underline{66.60} & \textbf{81.43} \\
    \bottomrule
  \end{tabularx}
  % Preserve the supplied Mean values, including those reported in OPPO.
\end{table*}

\begin{table}[!t]
  \centering
  \captionsetup{skip=6pt}
  \caption{Temporal input formats during SFT (\%). Mean denotes mean IoU within each grounding group. Overlay leads in mean tIoU and tR@0.5. \textbf{Bold} marks the best score.}
  \label{tab:representation-ablation}
  \rmfamily\fontsize{9}{11}\selectfont
  \setlength{\tabcolsep}{1.8pt}
  \renewcommand{\arraystretch}{1.0}
  \begin{tabularx}{\columnwidth}{@{}l*{6}{>{\centering\arraybackslash}X}@{}}
    \toprule
    \multirow{2}{*}{Setting} & \multicolumn{3}{c}{Temporal} & \multicolumn{3}{c}{Spatial} \\
    \cmidrule(lr){2-4}\cmidrule(lr){5-7}
    & Mean & R@0.1 & R@0.5 & Mean & R@0.1 & R@0.5 \\
    \midrule
    Textual & 45.56 & 73.33 & 45.76 & \textbf{34.85} & \textbf{63.93} & \textbf{36.61} \\
    NV-CoT~\cite{zhao2026nvcot} & 44.70 & \textbf{88.73} & 46.20 & 15.00 & 49.17 & 3.31 \\
    Timestamp~\cite{zhang2026timelens} & 53.15 & 84.44 & 49.84 & 22.96 & 55.19 & 20.22 \\
    \rowcolor{tabhighlight}
    Overlay~\cite{wu2025numberit} & \textbf{54.01} & 83.28 & \textbf{52.73} & 30.75 & 56.25 & 34.66 \\
    \bottomrule
  \end{tabularx}
\end{table}

\begin{table*}[!t]
  \begin{minipage}[t]{0.66\textwidth}
  \vspace{0pt}
  \centering
  \captionsetup{font=small,skip=5pt,justification=raggedright,singlelinecheck=false}
  \begin{minipage}[t][32pt][t]{\linewidth}
  \caption{Training ablations (\%). \ourmethod~leads in mean emotion score, mean tIoU and faithfulness. \textbf{Bold} marks the best scores.}
  \label{tab:training-ablation}
  \end{minipage}
  \rmfamily\fontsize{9}{11}\selectfont
  \setlength{\tabcolsep}{2pt}
  \renewcommand{\arraystretch}{1.0}
  \begin{tabularx}{\linewidth}{@{}l*{8}{>{\centering\arraybackslash}X}@{}}
    \toprule
    \multirow{2}{*}{Setting} & \multicolumn{4}{c}{MER-UniBench} & \multicolumn{4}{c}{\texttt{MEG-Bench}} \\
    \cmidrule(lr){2-5}\cmidrule(lr){6-9}
    & Senti. & Basic & Fine & Mean & Acc. & tIoU & sIoU & Faithful \\
    \midrule
    Baseline & 54.02 & 38.50 & 40.55 & 45.63 & 23.95 & 26.07 & 8.41 & 0.65 \\
    \quad + SFT & 76.35 & 48.53 & 54.56 & 61.56 & 49.51 & 54.01 & 30.75 & 16.83 \\
    \quad + \ourmethod~(w/o O) & 84.57 & 72.31 & \textbf{65.41} & 76.99 & \textbf{74.76} & 43.46 & \textbf{32.87} & 20.39 \\
    \rowcolor{tabhighlight}
    \quad + \ourmethod & \textbf{85.39} & \textbf{77.50} & 65.01 & \textbf{79.62} & 67.31 & \textbf{55.75} & 30.59 & \textbf{25.57} \\
    \bottomrule
  \end{tabularx}
  \end{minipage}\hfill
  \begin{minipage}[t]{0.32\textwidth}
    \vspace{0pt}
    \centering
\captionsetup{font=small,skip=5pt,justification=raggedright,singlelinecheck=false}
\begin{minipage}[t][32pt][t]{\linewidth}
\caption{Inference ablations (\%). \ourmethod~leads in mean emotion score.}
\label{tab:second-stage-ablation}
\end{minipage}
\rmfamily\fontsize{9}{11}\selectfont
\setlength{\tabcolsep}{2pt}
\renewcommand{\arraystretch}{1.0}
\begin{tabularx}{\linewidth}{@{}l*{4}{>{\centering\arraybackslash}X}@{}}
  \toprule
  Setting & Senti. & Basic & Fine & Mean \\[\dimexpr\aboverulesep+\belowrulesep+\cmidrulewidth\relax]
  \midrule
  Video-only & 64.48 & 47.81 & 49.36 & 55.39 \\
  Audio-only & 73.15 & 64.99 & 54.86 & 67.49 \\
  Full context & 81.29 & 58.22 & 58.97 & 68.56 \\
  Seq. CoT & 84.58 & 70.38 & \textbf{65.11 }& 76.11 \\
  \rowcolor{tabhighlight}
  \ourmethod & \textbf{85.39} & \textbf{77.50} & 65.01 & \textbf{79.62} \\
  \bottomrule
\end{tabularx}
\par\vspace{3pt}
\raggedright

  \end{minipage}
\end{table*}

% Queue Tables 4--6 on page 7 so they appear on page 8.

\subsection{Results on MER-UniBench}
\label{sec:results-mer-unibench}

Across nine datasets in Table~\ref{tab:mer-unibench}, Emotion-o3-7B achieves the highest mean score of 81.43\%, surpassing AffectGPT-RL by 1.45 percentage points and Emotion-LLaMA v2 by 2.91 points. It achieves the best results on MOSI, SIMSv2, and MER23, demonstrating strong performance across sentiment analysis and basic emotion recognition. Emotion-o3-3B also achieves a competitive mean score of 79.62\%, approaching the 79.98\% of AffectGPT-RL, and reaches 84.72\% on MOSEI. Scaling from 3B to 7B further improves the average performance across all three task groups. Overall, these results demonstrate the effectiveness of Emotion-o3 across diverse multimodal emotion recognition tasks.

\subsection{Ablation Studies and Analyses}

\noindent\textbf{Evidence representation.}
Table~\ref{tab:representation-ablation} compares different temporal input formats, including textual coordinates, continuous time/bbox prediction heads (NV-CoT~\cite{zhao2026nvcot}), interleaved textual timestamps and frames (Timestamp~\cite{zhang2026timelens}), and timestamp overlays on  video (Overlay~\cite{wu2025numberit}). Overlay achieves the highest mean tIoU of 54.01\% and tR@0.5 of 52.73\%, while maintaining competitive spatial grounding with a mean sIoU of 30.75\%. Timestamp overlays improve temporal grounding while causing the mildest reduction in spatial grounding relative to Textual. We therefore adopt it in Emotion-o3 to balance temporal and spatial grounding.

\noindent\textbf{Training strategies.}
Table~\ref{tab:training-ablation} compares different training strategies. \emph{Baseline} denotes the untuned Qwen2.5-Omni-3B model, while SFT variant fine-tunes it on the training split of \ourbench. \ourmethod~(w/o O) variant removes the Observation operation, requiring the model to explore and infer emotion directly from the full audiovisual input. 
SFT equips the model with basic spatiotemporal grounding and emotion reasoning capabilities, raising the mean emotion score from 45.63\% to 61.56\%, mean tIoU to 54.01\%, and mean sIoU to 30.75\%. \ourmethod~(w/o O) further improves emotion recognition to 76.99\%, but reduces mean tIoU to 43.46\%. Introducing \textit{Observation} in \ourmethod~raises mean tIoU to 55.75\% and the emotion score to 79.62\%. These gains indicate that observation-based training benefits temporal localization without a direct grounding reward. Faithful also increases from 20.39\% without Observation to 25.57\% with Observation, indicating that the observation stage supports emotion predictions with more adequately grounded evidence.

\begin{figure*}[!t]
  \centering
  \includegraphics[width=\textwidth]{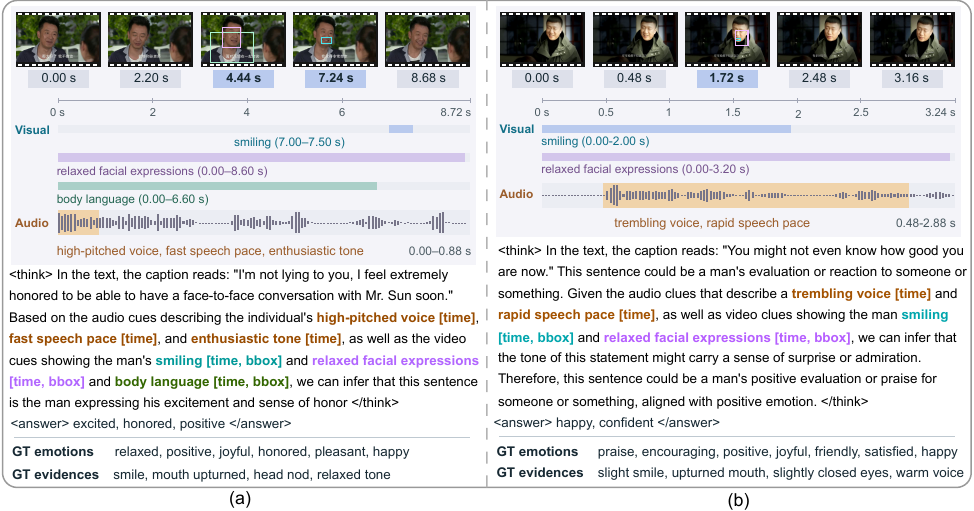}
  \caption{Emotion-o3 predictions and ground-truth annotations for two \ourbench~samples. (a) Rich and accurate audiovisual primitives support grounded emotion reasoning. (b) Joint inference over multiple primitives helps resolve ambiguity in individual cues.}
  \label{fig:meg-case-study}
\end{figure*}

\noindent\textbf{Inference strategies.}
Table~\ref{tab:second-stage-ablation} compares different inference strategies.
Video-only and Audio-only variant use a single modality, while Full context variant additionally provides the original audiovisual input and rationale alongside local observations.
Seq.\,CoT interleaves reasoning with sequential observations.
Audio-only and Video-only variants achieve mean emotion scores of 67.49\% and 55.39\%, respectively, while \ourmethod~reaches 79.62\%, demonstrating the complementary contributions of visual and audio emotion primitives. It also outperforms Full context variant by 11.06 points, suggesting that the local observations preserve the key information needed for emotion inference. Compared with Seq.\,CoT, \ourmethod~achieves a further gain of 3.51 points, highlighting the benefit of joint inference based on all the local observations.

\noindent\textbf{Qualitative Analysis.}
Fig.~\ref{fig:meg-case-study} presents two examples of emotion reasoning with grounded audiovisual primitives.
In Fig.~\ref{fig:meg-case-study} (a), Emotion-o3 identifies rich primitives across modalities, temporal intervals, and spatial regions, including an \textit{enthusiastic tone} near the beginning and a \textit{brief smile} localized to the mouth region later in the video.
The primitives and emotions closely align with the ground-truth annotations, providing support for emotion reasoning.
In Fig.~\ref{fig:meg-case-study} (b), a \textit{trembling voice} alone could suggest a negative emotion, introducing ambiguity into emotion inference.
By jointly considering \textit{smiling} and \textit{relaxed facial expressions}, the model arrives at a positive interpretation consistent with the reference annotations.
This case illustrates how multiple primitives help resolve ambiguity in individual cues.
Further qualitative discussion is provided in \S\ref{app:qualitative-analysis}.

% Figure~\ref{fig:meg-case-study} illustrates how Emotion-o3 employs \texttt{EOI-CoT} to generate reasoning rationale with \textit{Emotion Primitives} and emotions that align with ground-truth annotations. Further qualitative discussion is provided in Appendix~\ref{app:qualitative-analysis}.

\FloatBarrier

\section{Conclusion}

We introduced Thinking with Emotion Primitives, a reasoning paradigm built on structured audiovisual evidence units that couple semantic descriptions with spatiotemporal grounding, making emotion evidence verifiable and actionable. We constructed \ourbench~with expert-verified emotion primitive annotations to support training and evaluation. With \ourmethod, Emotion-o3 progresses from global audiovisual exploration to targeted  observation and holistic emotion reasoning. On \ourbench, Emotion-o3-7B surpasses Gemini-3.8-Flash in spatiotemporal grounding. Emotion-o3 demonstrates strong performance in both evidence spatiotemporal grounding and multimodal emotion reasoning, paving the way from conventional emotion recognition to more interpretable emotion understanding.

\clearpage
\section*{LLM Usage Statement}

Generative AI tools were used in this work in two main capacities: (1) for language editing and
presentation support in the writing of this manuscript, and (2) as an integral part of the research
methodology.
In the research workflow, Qwen3-VL helped refine temporal intervals for body-action cues during data construction. Human experts verified and corrected the resulting annotations. We benchmarked commercial multimodal models, including Qwen3.8-Omni-Flash, Qwen3.5-Omni-Plus, Gemini-3.8-Flash, and Gemini-4-Argon, alongside open-source baselines. The authors reviewed and verified all
AI-generated content, checked technical statements against the implemented method and reported
experiments, and take full responsibility for the final content, including any remaining errors.

{
    \small
    \setlength{\bibsep}{1pt}
    \bibliographystyle{ieeenat_fullname}
    \bibliography{main}

\begin{thebibliography}{60}
\providecommand{\natexlab}[1]{#1}
\providecommand{\url}[1]{\texttt{#1}}
\expandafter\ifx\csname urlstyle\endcsname\relax
  \providecommand{\doi}[1]{doi: #1}\else
  \providecommand{\doi}{doi: \begingroup \urlstyle{rm}\Url}\fi

\bibitem[{Alibaba Cloud}(2026)]{alibaba2026qwen38omni}
{Alibaba Cloud}.
\newblock {Qwen3.8-Omni-Flash Officially Released}.
\newblock
  \url{https://www.alibabacloud.com/en/news/product/qwen38-omni-flash-officially-released-o86},
  2026.
\newblock Accessed November 6, 2026.

\bibitem[Bagher~Zadeh et~al.(2018)Bagher~Zadeh, Liang, Poria, Cambria, and
  Morency]{zadeh2018mosei}
AmirAli Bagher~Zadeh, Paul~Pu Liang, Soujanya Poria, Erik Cambria, and
  Louis-Philippe Morency.
\newblock Multimodal language analysis in the wild: {CMU}-{MOSEI} dataset and
  interpretable dynamic fusion graph.
\newblock In \emph{ACL}, 2018.

\bibitem[Bai et~al.(2025)Bai, Cai, Chen, Chen, Chen, Cheng, Deng, Ding, Gao,
  Ge, Ge, Guo, Huang, Huang, Huang, Hui, Jiang, Li, Li, Li, Li, Lin, Lin, Liu,
  Liu, Liu, Liu, Liu, Liu, Lu, Luo, Lv, Men, Meng, Ren, Ren, Song, Sun, Tang,
  Tu, Wan, Wang, Wang, Wang, Wang, Xie, Xu, Xu, Xu, Yang, Yang, Yang, Yang, Yu,
  Zhang, Zhang, Zhang, Zheng, Zhong, Zhou, Zhou, Zhou, Zhu, and
  Zhu]{bai2025qwen3vl}
Shuai Bai, Yuxuan Cai, Ruizhe Chen, Keqin Chen, Xionghui Chen, Zesen Cheng,
  Lianghao Deng, Wei Ding, Chang Gao, Chunjiang Ge, Wenbin Ge, Zhifang Guo,
  Qidong Huang, Jie Huang, Fei Huang, Binyuan Hui, Shutong Jiang, Zhaohai Li,
  Mingsheng Li, Mei Li, Kaixin Li, Zicheng Lin, Junyang Lin, Xuejing Liu,
  Jiawei Liu, Chenglong Liu, Yang Liu, Dayiheng Liu, Shixuan Liu, Dunjie Lu,
  Ruilin Luo, Chenxu Lv, Rui Men, Lingchen Meng, Xuancheng Ren, Xingzhang Ren,
  Sibo Song, Yuchong Sun, Jun Tang, Jianhong Tu, Jianqiang Wan, Peng Wang,
  Pengfei Wang, Qiuyue Wang, Yuxuan Wang, Tianbao Xie, Yiheng Xu, Haiyang Xu,
  Jin Xu, Zhibo Yang, Mingkun Yang, Jianxin Yang, An Yang, Bowen Yu, Fei Zhang,
  Hang Zhang, Xi Zhang, Bo Zheng, Humen Zhong, Jingren Zhou, Fan Zhou, Jing
  Zhou, Yuanzhi Zhu, and Ke Zhu.
\newblock {Qwen3-VL Technical Report}.
\newblock \emph{arXiv preprint arXiv:2511.21631}, 2025.

\bibitem[Busso et~al.(2008)Busso, Bulut, Lee, Kazemzadeh, Mower, Kim, Chang,
  Lee, and Narayanan]{busso2008iemocap}
Carlos Busso, Murtaza Bulut, Chi-Chun Lee, Abe Kazemzadeh, Emily Mower, Samuel
  Kim, Jeannette Chang, Sungbok Lee, and Shrikanth~S. Narayanan.
\newblock {IEMOCAP}: Interactive emotional dyadic motion capture database.
\newblock \emph{Language Resources and Evaluation}, 2008.

\bibitem[Carion et~al.(2020)Carion, Massa, Synnaeve, Usunier, Kirillov, and
  Zagoruyko]{carion2020detr}
Nicolas Carion, Francisco Massa, Gabriel Synnaeve, Nicolas Usunier, Alexander
  Kirillov, and Sergey Zagoruyko.
\newblock End-to-end object detection with transformers.
\newblock In \emph{ECCV}, 2020.

\bibitem[Chen et~al.(2023)Chen, Aymanns, Minegishi, Matsuda, Talabot,
  G{\"u}nel, Dickson, and Ramdya]{chen2023ascending}
Chin-Lin Chen, Florian Aymanns, Ryo Minegishi, Victor D.~V. Matsuda, Nicolas
  Talabot, Semih G{\"u}nel, Barry~J. Dickson, and Pavan Ramdya.
\newblock Ascending neurons convey behavioral state to integrative sensory and
  action selection brain regions.
\newblock \emph{Nature Neuroscience}, 26\penalty0 (4):\penalty0 682--695, 2023.

\bibitem[Cheng et~al.(2024)Cheng, Cheng, He, Sun, Wang, Lin, Lian, Peng, and
  Hauptmann]{cheng2024emotionllama}
Zebang Cheng, Zhi-Qi Cheng, Jun-Yan He, Jingdong Sun, Kai Wang, Yuxiang Lin,
  Zheng Lian, Xiaojiang Peng, and Alexander Hauptmann.
\newblock {Emotion-LLaMA}: Multimodal emotion recognition and reasoning with
  instruction tuning.
\newblock In \emph{NIPS}, 2024.

\bibitem[Cheng et~al.(2026)Cheng, Hu, Liu, Si, Li, and Gong]{cheng2026vstar}
Zixu Cheng, Jian Hu, Ziquan Liu, Chenyang Si, Wei Li, and Shaogang Gong.
\newblock {V-STaR: Benchmarking Video-LLMs on Video Spatio-Temporal Reasoning}.
\newblock In \emph{Findings of CVPR}, 2026.

\bibitem[Cheong et~al.(2021)Cheong, Jolly, Xie, Byrne, Kenney, and
  Chang]{cheong2021pyfeat}
Jin~Hyun Cheong, Eshin Jolly, Tiankang Xie, Sophie Byrne, Matthew Kenney, and
  Luke~J. Chang.
\newblock {Py-Feat}: Python facial expression analysis toolbox.
\newblock \emph{arXiv preprint arXiv:2104.03509}, 2021.

\bibitem[Chu et~al.(2023)Chu, Xu, Zhou, Yang, Zhang, Yan, Zhou, and
  Zhou]{chu2023qwenaudio}
Yunfei Chu, Jin Xu, Xiaohuan Zhou, Qian Yang, Shiliang Zhang, Zhijie Yan, Chang
  Zhou, and Jingren Zhou.
\newblock {Qwen-Audio: Advancing Universal Audio Understanding via Unified
  Large-Scale Audio-Language Models}.
\newblock \emph{arXiv preprint arXiv:2311.07919}, 2023.

\bibitem[Cui et~al.(2026)Cui, Xu, Wang, Yu, Sun, Xu, Wang, He, Ma, Cai, Gui,
  Zhang, Sun, Huang, Chen, Lin, Liu, Gui, Han, Wen, Liu, Wang, Zhang, Wei,
  Chen, Li, Fang, Zhou, Li, Zeng, Xiao, Lin, Han, Sun, Liu, and
  Yao]{openbmb2026minicpmo45}
Junbo Cui, Bokai Xu, Chongyi Wang, Tianyu Yu, Weiyue Sun, Yingjing Xu, Tianran
  Wang, Zhihui He, Wenshuo Ma, Tianchi Cai, Jiancheng Gui, Luoyuan Zhang, Xian
  Sun, Fuwei Huang, Moye Chen, Zhuo Lin, Hanyu Liu, Qingxin Gui, Qingzhe Han,
  Yuyang Wen, Huiping Liu, Rongkang Wang, Yaqi Zhang, Hongliang Wei, Chi Chen,
  You Li, Kechen Fang, Jie Zhou, Yuxuan Li, Guoyang Zeng, Chaojun Xiao, Yankai
  Lin, Xu Han, Maosong Sun, Zhiyuan Liu, and Yuan Yao.
\newblock {MiniCPM-o 4.5: Towards Real-Time Full-Duplex Omni-Modal
  Interaction}.
\newblock \emph{arXiv preprint arXiv:2604.27393}, 2026.

\bibitem[De~Plaen et~al.(2023)De~Plaen, De~Plaen, Suykens, Proesmans,
  Tuytelaars, and Van~Gool]{de2023unbalanced}
Henri De~Plaen, Pierre-Fran{\c{c}}ois De~Plaen, Johan~AK Suykens, Marc
  Proesmans, Tinne Tuytelaars, and Luc Van~Gool.
\newblock Unbalanced optimal transport: A unified framework for object
  detection.
\newblock In \emph{CVPR}, 2023.

\bibitem[Eyben et~al.(2010)Eyben, W{\"o}llmer, and
  Schuller]{eyben2010opensmile}
Florian Eyben, Martin W{\"o}llmer, and Bj{\"o}rn Schuller.
\newblock {openSMILE}: The munich versatile and fast open-source audio feature
  extractor.
\newblock In \emph{ACM MM}, 2010.

\bibitem[Gao et~al.(2017)Gao, Sun, Yang, and Nevatia]{gao2017tall}
Jiyang Gao, Chen Sun, Zhenheng Yang, and Ram Nevatia.
\newblock {TALL}: Temporal activity localization via language query.
\newblock In \emph{ICCV}, 2017.

\bibitem[Gao et~al.(2022)Gao, Chen, Niu, Shao, and Xiao]{gao2022classification}
Kaifeng Gao, Long Chen, Yulei Niu, Jian Shao, and Jun Xiao.
\newblock Classification-then-grounding: Reformulating video scene graphs as
  temporal bipartite graphs.
\newblock In \emph{CVPR}, 2022.

\bibitem[{Google DeepMind}(2026{\natexlab{a}})]{google2026gemini38}
{Google DeepMind}.
\newblock {Gemini 3.8 Flash Model Card}.
\newblock \url{https://deepmind.google/models/model-cards/gemini-3-8-flash/},
  2026{\natexlab{a}}.
\newblock Accessed November 6, 2026.

\bibitem[{Google DeepMind}(2026{\natexlab{b}})]{google2026gemini4}
{Google DeepMind}.
\newblock {Gemini 4 Argon Model Card}.
\newblock \url{https://deepmind.google/models/model-cards/gemini-4-argon/},
  2026{\natexlab{b}}.
\newblock Accessed November 6, 2026.

\bibitem[Han et~al.(2026{\natexlab{a}})Han, Zhu, Tong, Qin, Wang, Zhang, Chen,
  Guo, Ran, Lu, and Yang]{han2026merr1}
Zhiyuan Han, Beier Zhu, Wenwen Tong, Chengwei Qin, Xinyi Wang, Jiayu Zhang,
  Jiangnan Chen, Hewei Guo, Dongchuan Ran, Lewei Lu, and Xun Yang.
\newblock {MER-R1: Multimodal Emotion Reasoning via Slow-Fast Thinking
  Synergy}.
\newblock \emph{arXiv preprint arXiv:2606.27652}, 2026{\natexlab{a}}.

\bibitem[Han et~al.(2026{\natexlab{b}})Han, Zhu, Tong, Shao, Song, Wang, Chen,
  Lu, and Yang]{han2026oppo}
Zhiyuan Han, Beier Zhu, Wenwen Tong, Pengyang Shao, Peipei Song, Xinyi Wang,
  Jiangnan Chen, Lewei Lu, and Xun Yang.
\newblock Omni-perception policy optimization for multimodal emotion reasoning.
\newblock In \emph{ICML}, 2026{\natexlab{b}}.

\bibitem[Huang et~al.(2026)Huang, Lin, Yang, Feng, Zhu, Yang, and
  Chen]{huang2026nanoemox}
Jiahao Huang, Fengyan Lin, Xuechao Yang, Chen Feng, Kexin Zhu, Xu Yang, and
  Zhide Chen.
\newblock {Nano-EmoX}: Unifying multimodal emotional intelligence from
  perception to empathy.
\newblock In \emph{CVPR}, 2026.

\bibitem[Jin et~al.(2023)Jin, Takanobu, Zhang, Cao, and Yuan]{jin2023chatunivi}
Peng Jin, Ryuichi Takanobu, Wancai Zhang, Xiaochun Cao, and Li Yuan.
\newblock {Chat-UniVi: Unified Visual Representation Empowers Large Language
  Models with Image and Video Understanding}.
\newblock \emph{arXiv preprint arXiv:2311.08046}, 2023.

\bibitem[Kamath et~al.(2021)Kamath, Singh, LeCun, Synnaeve, Misra, and
  Carion]{kamath2021mdetr}
Aishwarya Kamath, Mannat Singh, Yann LeCun, Gabriel Synnaeve, Ishan Misra, and
  Nicolas Carion.
\newblock Mdetr-modulated detection for end-to-end multi-modal understanding.
\newblock In \emph{ICCV}, 2021.

\bibitem[Lei et~al.(2021)Lei, Berg, and Bansal]{lei2021detecting}
Jie Lei, Tamara~L Berg, and Mohit Bansal.
\newblock Detecting moments and highlights in videos via natural language
  queries.
\newblock In \emph{NIPS}, 2021.

\bibitem[Li et~al.(2023{\natexlab{a}})Li, Wang, He, Li, Wang, Liu, Wang, Xu,
  Chen, Luo, Wang, and Qiao]{li2023mvbench}
Kunchang Li, Yali Wang, Yinan He, Yizhuo Li, Yi Wang, Yi Liu, Zun Wang, Jilan
  Xu, Guo Chen, Ping Luo, Limin Wang, and Yu Qiao.
\newblock {MVBench: A Comprehensive Multi-modal Video Understanding Benchmark}.
\newblock \emph{arXiv preprint arXiv:2311.17005}, 2023{\natexlab{a}}.

\bibitem[Li et~al.(2023{\natexlab{b}})Li, Wang, and Jia]{li2023llamavid}
Yanwei Li, Chengyao Wang, and Jiaya Jia.
\newblock {LLaMA-VID: An Image is Worth 2 Tokens in Large Language Models}.
\newblock \emph{arXiv preprint arXiv:2311.17043}, 2023{\natexlab{b}}.

\bibitem[Lian et~al.(2023)Lian, Sun, Sun, Chen, Xu, Wang, Xu, He, Li, Zhao,
  Liu, Liu, Yi, Wang, Cambria, Zhao, Schuller, and Tao]{lian2023mer}
Zheng Lian, Haiyang Sun, Licai Sun, Kang Chen, Mingyu Xu, Kexin Wang, Ke Xu, Yu
  He, Ying Li, Jinming Zhao, Ye Liu, Bin Liu, Jiangyan Yi, Meng Wang, Erik
  Cambria, Guoying Zhao, Björn~W. Schuller, and Jianhua Tao.
\newblock {MER 2023: Multi-label Learning, Modality Robustness, and
  Semi-Supervised Learning}.
\newblock \emph{arXiv preprint arXiv:2304.08981}, 2023.

\bibitem[Lian et~al.(2024{\natexlab{a}})Lian, Sun, Sun, Chen, Chen, Gu, Wen,
  Chen, Zhang, Yao, et~al.]{lian2024ov}
Zheng Lian, Haiyang Sun, Licai Sun, Haoyu Chen, Lan Chen, Hao Gu, Zhuofan Wen,
  Shun Chen, Siyuan Zhang, Hailiang Yao, et~al.
\newblock Ov-mer: Towards open-vocabulary multimodal emotion recognition.
\newblock \emph{arXiv preprint arXiv:2410.01495}, 2024{\natexlab{a}}.

\bibitem[Lian et~al.(2024{\natexlab{b}})Lian, Sun, Sun, Wen, Zhang, Chen, Gu,
  Zhao, Ma, Chen, Yi, Liu, Xu, Liu, Cambria, Zhao, Schuller, and
  Tao]{lian2024mer}
Zheng Lian, Haiyang Sun, Licai Sun, Zhuofan Wen, Siyuan Zhang, Shun Chen, Hao
  Gu, Jinming Zhao, Ziyang Ma, Xie Chen, Jiangyan Yi, Rui Liu, Kele Xu, Bin
  Liu, Erik Cambria, Guoying Zhao, Björn~W. Schuller, and Jianhua Tao.
\newblock {MER 2024: Semi-Supervised Learning, Noise Robustness, and
  Open-Vocabulary Multimodal Emotion Recognition}.
\newblock \emph{arXiv preprint arXiv:2404.17113}, 2024{\natexlab{b}}.

\bibitem[Lian et~al.(2025{\natexlab{a}})Lian, Chen, Chen, Sun, Sun, Ren, Cheng,
  Liu, Liu, Peng, Yi, and Tao]{lian2025affectgpt}
Zheng Lian, Haoyu Chen, Lan Chen, Haiyang Sun, Licai Sun, Yong Ren, Zebang
  Cheng, Bin Liu, Rui Liu, Xiaojiang Peng, Jiangyan Yi, and Jianhua Tao.
\newblock {AffectGPT}: A new dataset, model, and benchmark for emotion
  understanding with multimodal large language models.
\newblock In \emph{ICML}, 2025{\natexlab{a}}.

\bibitem[Lian et~al.(2025{\natexlab{b}})Lian, Liu, Xu, Liu, Liu, Zhang, Liu,
  Li, Cheng, Zuo, et~al.]{lian2025mer}
Zheng Lian, Rui Liu, Kele Xu, Bin Liu, Xuefei Liu, Yazhou Zhang, Xin Liu, Yong
  Li, Zebang Cheng, Haolin Zuo, et~al.
\newblock Mer 2025: When affective computing meets large language models.
\newblock In \emph{ACM MM}, 2025{\natexlab{b}}.

\bibitem[Lian et~al.(2026)Lian, Zhang, Chen, Zhang, Liu, Wu, Chen, Li, Peng,
  He, and Tao]{lian2026affectgptrl}
Zheng Lian, Fan Zhang, Lan Chen, Yazhou Zhang, Rui Liu, Jinyang Wu, Haoyu Chen,
  Xiaobai Li, Xiaojiang Peng, Bin He, and Jianhua Tao.
\newblock {AffectGPT-RL: Revealing Roles of Reinforcement Learning in
  Open-Vocabulary Emotion Recognition}.
\newblock In \emph{NIPS}, 2026.

\bibitem[Liu et~al.(2022)Liu, Yuan, Mao, Liang, Yang, Qiu, Cheng, Li, Xu, and
  Gao]{liu2022simsv2}
Yihe Liu, Ziqi Yuan, Huisheng Mao, Zhiyun Liang, Wanqiuyue Yang, Yuanzhe Qiu,
  Tie Cheng, Xiaoteng Li, Hua Xu, and Kai Gao.
\newblock {Make Acoustic and Visual Cues Matter: CH-SIMS v2.0 Dataset and
  AV-Mixup Consistent Module}.
\newblock \emph{arXiv preprint arXiv:2209.02604}, 2022.

\bibitem[Lu et~al.(2026)Lu, Ma, Chen, Luo, Wu, Pan, Liu, Lin, Li, Liu, Hao,
  Gao, Nie, Wei, Xie, Chen, and Zeng]{lu2026visualprimitives}
Ruijie Lu, Yiyang Ma, Xiaokang Chen, Lingxiao Luo, Zhiyu Wu, Zizheng Pan,
  Xingchao Liu, Yutong Lin, Hao Li, Wen Liu, Zhewen Hao, Xi Gao, Shaoheng Nie,
  Yixuan Wei, Zhenda Xie, Ting Chen, and Gang Zeng.
\newblock Thinking with visual primitives.
\newblock Technical report, DeepSeek-AI, 2026.

\bibitem[Lugaresi et~al.(2019)Lugaresi, Tang, Nash, McClanahan, Uboweja, Hays,
  Zhang, Chang, Yong, Lee, Chang, Hua, Georg, and
  Grundmann]{lugaresi2019mediapipe}
Camillo Lugaresi, Jiuqiang Tang, Hadon Nash, Chris McClanahan, Esha Uboweja,
  Michael Hays, Fan Zhang, Chuo-Ling Chang, Ming~Guang Yong, Juhyun Lee,
  Wan-Teh Chang, Wei Hua, Manfred Georg, and Matthias Grundmann.
\newblock {MediaPipe}: A framework for building perception pipelines.
\newblock \emph{arXiv preprint arXiv:1906.08172}, 2019.

\bibitem[Luo et~al.(2026)Luo, Li, Xu, Zhang, Chen, Han, Chen, Huang, Fei, Lee,
  et~al.]{luo2026unveiling}
Meng Luo, Bobo Li, Shanqing Xu, Shize Zhang, Qiuchan Chen, Menglu Han, Wenhao
  Chen, Yanxiang Huang, Hao Fei, Mong-Li Lee, et~al.
\newblock Unveiling the cognitive compass: Theory-of-mind-guided multimodal
  emotion reasoning.
\newblock In \emph{ICLR}, 2026.

\bibitem[Meng et~al.(2026)Meng, Li, Wang, Tan, Zhang, Kong, Tong, Wang, Teng,
  Wang, and Wang]{meng2026openo3video}
Jiahao Meng, Xiangtai Li, Haochen Wang, Yue Tan, Tao Zhang, Lingdong Kong,
  Yunhai Tong, Anran Wang, Zhiyang Teng, Yujing Wang, and Zhuochen Wang.
\newblock {Open-o3-Video: Grounded Video Reasoning with Explicit
  Spatio-Temporal Evidence}.
\newblock In \emph{ICML}, 2026.

\bibitem[Peng et~al.(2026)Peng, Chen, Cheng, Peng, Wu, Dong, Tu, Hu, Huang,
  Lin, He, Wang, Lian, and Cheng]{peng2026emotionllamav2}
Xiaojiang Peng, Jingyi Chen, Zebang Cheng, Bao Peng, Fengyi Wu, Yifei Dong,
  Shuyuan Tu, Qiyu Hu, Huiting Huang, Yuxiang Lin, Jun-Yan He, Kai Wang, Zheng
  Lian, and Zhi-Qi Cheng.
\newblock {Emotion-LLaMAv2 and MMEVerse: A New Framework and Benchmark for
  Multimodal Emotion Understanding}.
\newblock \emph{arXiv preprint arXiv:2601.16449}, 2026.

\bibitem[Poria et~al.(2019)Poria, Hazarika, Majumder, Naik, Cambria, and
  Mihalcea]{poria2019meld}
Soujanya Poria, Devamanyu Hazarika, Navonil Majumder, Gautam Naik, Erik
  Cambria, and Rada Mihalcea.
\newblock {MELD}: A multimodal multi-party dataset for emotion recognition in
  conversations.
\newblock In \emph{ACL}, 2019.

\bibitem[{Qwen Team}(2026)]{qwen2026qwen35omni}
{Qwen Team}.
\newblock {Qwen3.5-Omni Technical Report}.
\newblock \emph{arXiv preprint arXiv:2604.15804}, 2026.

\bibitem[Scherer(2009)]{scherer2009dynamic}
Klaus~R. Scherer.
\newblock The dynamic architecture of emotion: Evidence for the component
  process model.
\newblock \emph{Cognition and Emotion}, 23\penalty0 (7):\penalty0 1307--1351,
  2009.

\bibitem[Shao et~al.(2024)Shao, Wang, Zhu, Xu, Song, Bi, Zhang, Zhang, Li, Wu,
  and Guo]{shao2024deepseekmath}
Zhihong Shao, Peiyi Wang, Qihao Zhu, Runxin Xu, Junxiao Song, Xiao Bi, Haowei
  Zhang, Mingchuan Zhang, Y.~K. Li, Y. Wu, and Daya Guo.
\newblock {DeepSeekMath}: Pushing the limits of mathematical reasoning in open
  language models.
\newblock \emph{arXiv preprint arXiv:2402.03300}, 2024.

\bibitem[Shi et~al.(2026)Shi, Wang, Guo, Wang, Zhang, Zhang, Guo, Hao, Xi,
  Yang, Xu, Zhou, and Lin]{shi2026qwen3asr}
Xian Shi, Xiong Wang, Zhifang Guo, Yongqi Wang, Pei Zhang, Xinyu Zhang, Zishan
  Guo, Hongkun Hao, Yu Xi, Baosong Yang, Jin Xu, Jingren Zhou, and Junyang Lin.
\newblock {Qwen3-ASR} technical report.
\newblock \emph{arXiv preprint arXiv:2601.21337}, 2026.

\bibitem[Su et~al.(2023)Su, Lan, Li, Xu, Wang, and Cai]{su2023pandagpt}
Yixuan Su, Tian Lan, Huayang Li, Jialu Xu, Yan Wang, and Deng Cai.
\newblock {PandaGPT: One Model To Instruction-Follow Them All}.
\newblock \emph{arXiv preprint arXiv:2305.16355}, 2023.

\bibitem[Tang et~al.(2023)Tang, Yu, Sun, Chen, Tan, Li, Lu, Ma, and
  Zhang]{tang2023salmonn}
Changli Tang, Wenyi Yu, Guangzhi Sun, Xianzhao Chen, Tian Tan, Wei Li, Lu Lu,
  Zejun Ma, and Chao Zhang.
\newblock {SALMONN: Towards Generic Hearing Abilities for Large Language
  Models}.
\newblock \emph{arXiv preprint arXiv:2310.13289}, 2023.

\bibitem[Wang et~al.(2026)Wang, Liu, Zhang, Chen, Li, and
  Meng]{wang2026emotionthinker}
Dingdong Wang, Shujie Liu, Tianhua Zhang, Youjun Chen, Jinyu Li, and Helen
  Meng.
\newblock Emotionthinker: Prosody-aware reinforcement learning for explainable
  speech emotion reasoning.
\newblock In \emph{ICLR}, 2026.

\bibitem[Wu et~al.(2025)Wu, Hu, Sun, Zhou, Zhu, Rao, Schiele, and
  Yang]{wu2025numberit}
Yongliang Wu, Xinting Hu, Yuyang Sun, Yizhou Zhou, Wenbo Zhu, Fengyun Rao,
  Bernt Schiele, and Xu Yang.
\newblock Number it: Temporal grounding videos like flipping manga.
\newblock In \emph{CVPR}, 2025.

\bibitem[Xu et~al.(2025{\natexlab{a}})Xu, Guo, He, Hu, He, Bai, Chen, Wang,
  Fan, Dang, Zhang, Wang, Chu, and Lin]{xu2025qwen25omni}
Jin Xu, Zhifang Guo, Jinzheng He, Hangrui Hu, Ting He, Shuai Bai, Keqin Chen,
  Jialin Wang, Yang Fan, Kai Dang, Bin Zhang, Xiong Wang, Yunfei Chu, and
  Junyang Lin.
\newblock {Qwen2.5-Omni Technical Report}.
\newblock \emph{arXiv preprint arXiv:2503.20215}, 2025{\natexlab{a}}.

\bibitem[Xu et~al.(2025{\natexlab{b}})Xu, Guo, Hu, Chu, Wang, He, Wang, Shi,
  He, Zhu, Lv, Wang, Guo, Wang, Ma, Zhang, Zhang, Hao, Guo, Yang, Zhang, Ma,
  Wei, Bai, Chen, Liu, Wang, Yang, Liu, Ren, Zheng, Men, Zhou, Yu, Yang, Yu,
  Zhou, and Lin]{xu2025qwen3omni}
Jin Xu, Zhifang Guo, Hangrui Hu, Yunfei Chu, Xiong Wang, Jinzheng He, Yuxuan
  Wang, Xian Shi, Ting He, Xinfa Zhu, Yuanjun Lv, Yongqi Wang, Dake Guo, He
  Wang, Linhan Ma, Pei Zhang, Xinyu Zhang, Hongkun Hao, Zishan Guo, Baosong
  Yang, Bin Zhang, Ziyang Ma, Xipin Wei, Shuai Bai, Keqin Chen, Xuejing Liu,
  Peng Wang, Mingkun Yang, Dayiheng Liu, Xingzhang Ren, Bo Zheng, Rui Men, Fan
  Zhou, Bowen Yu, Jianxin Yang, Le Yu, Jingren Zhou, and Junyang Lin.
\newblock {Qwen3-Omni Technical Report}.
\newblock \emph{arXiv preprint arXiv:2509.17765}, 2025{\natexlab{b}}.

\bibitem[Ye et~al.(2023)Ye, Xu, Xu, Ye, Yan, Zhou, Wang, Hu, Shi, Shi, Li, Xu,
  Chen, Tian, Qian, Zhang, Huang, and Zhou]{ye2023mplugowl}
Qinghao Ye, Haiyang Xu, Guohai Xu, Jiabo Ye, Ming Yan, Yiyang Zhou, Junyang
  Wang, Anwen Hu, Pengcheng Shi, Yaya Shi, Chenliang Li, Yuanhong Xu, Hehong
  Chen, Junfeng Tian, Qi Qian, Ji Zhang, Fei Huang, and Jingren Zhou.
\newblock {mPLUG-Owl: Modularization Empowers Large Language Models with
  Multimodality}.
\newblock \emph{arXiv preprint arXiv:2304.14178}, 2023.

\bibitem[Yu et~al.(2020)Yu, Xu, Meng, Zhu, Ma, Wu, Zou, and Yang]{yu2020sims}
Wenmeng Yu, Hua Xu, Fanyang Meng, Yilin Zhu, Yixiao Ma, Jiele Wu, Jiyun Zou,
  and Kaicheng Yang.
\newblock {CH}-{SIMS}: A {C}hinese multimodal sentiment analysis dataset with
  fine-grained annotation of modality.
\newblock In \emph{ACL}, 2020.

\bibitem[Zadeh et~al.(2016)Zadeh, Zellers, Pincus, and Morency]{zadeh2016mosi}
Amir Zadeh, Rowan Zellers, Eli Pincus, and Louis-Philippe Morency.
\newblock {MOSI: Multimodal Corpus of Sentiment Intensity and Subjectivity
  Analysis in Online Opinion Videos}.
\newblock \emph{arXiv preprint arXiv:1606.06259}, 2016.

\bibitem[Zhang et~al.(2026{\natexlab{a}})Zhang, Wang, Ge, Ge, Li, Shan, and
  Wang]{zhang2026timelens}
Jun Zhang, Teng Wang, Yuying Ge, Yixiao Ge, Xinhao Li, Ying Shan, and Limin
  Wang.
\newblock {TimeLens}: Rethinking video temporal grounding with multimodal
  {LLMs}.
\newblock In \emph{CVPR}, 2026{\natexlab{a}}.

\bibitem[Zhang et~al.(2026{\natexlab{b}})Zhang, Pan, Kumar, Saini, Erdogan,
  Yang, Kang, Huang, Sato, and Kong]{zhang2026castbench}
Mingfang Zhang, Jingjing Pan, Ashutosh Kumar, Rajat Saini, Mustafa Erdogan,
  Hsuan-Kung Yang, Caixin Kang, Yifei Huang, Yoichi Sato, and Quan Kong.
\newblock {CaST-Bench: Benchmarking Causal Chain-Grounded Spatio-Temporal
  Reasoning for Video Question Answering}.
\newblock In \emph{CVPR}, 2026{\natexlab{b}}.

\bibitem[Zhang et~al.(2025)Zhang, Li, Long, Zhang, Lin, Yang, Xie, Yang, Liu,
  Lin, Huang, and Zhou]{zhang2025qwenembedding}
Yanzhao Zhang, Mingxin Li, Dingkun Long, Xin Zhang, Huan Lin, Baosong Yang,
  Pengjun Xie, An Yang, Dayiheng Liu, Junyang Lin, Fei Huang, and Jingren Zhou.
\newblock {Qwen3 Embedding}: Advancing text embedding and reranking through
  foundation models.
\newblock \emph{arXiv preprint arXiv:2506.05176}, 2025.

\bibitem[Zhang et~al.(2020)Zhang, Zhao, Zhao, Wang, Liu, and
  Gao]{zhang2020vidstg}
Zhu Zhang, Zhou Zhao, Yang Zhao, Qi Wang, Huasheng Liu, and Lianli Gao.
\newblock {Where Does It Exist: Spatio-Temporal Video Grounding for Multi-Form
  Sentences}.
\newblock In \emph{CVPR}, 2020.

\bibitem[Zhang et~al.(2026{\natexlab{c}})Zhang, Song, Hu, Jia, Yang, and
  Chang]{zhang2026dar}
Zhiyan Zhang, Peipei Song, Jinpeng Hu, Jingyang Jia, Xun Yang, and Xiaojun
  Chang.
\newblock {Benchmarking Dynamic Affective Reasoning: A Viewer-Centric Video
  Emotion Dataset}.
\newblock In \emph{ECCV}, 2026{\natexlab{c}}.

\bibitem[Zhang et~al.(2026{\natexlab{d}})Zhang, Yang, Jiang, Lu, Lu, Lian,
  Zeng, and Hu]{zhang2026affectseek}
Zhen Zhang, Yuhang Yang, Yunxiang Jiang, Yuhuan Lu, Haifeng Lu, Zheng Lian,
  Runhao Zeng, and Xiping Hu.
\newblock {AffectSeek: Agentic Affective Understanding in Long Videos under
  Vague User Queries}.
\newblock \emph{arXiv preprint arXiv:2605.05640}, 2026{\natexlab{d}}.

\bibitem[Zhao et~al.(2025{\natexlab{a}})Zhao, Wei, and Bo]{zhao2025r1omni}
Jiaxing Zhao, Xihan Wei, and Liefeng Bo.
\newblock {R1-Omni: Explainable Omni-Multimodal Emotion Recognition with
  Reinforcement Learning}.
\newblock \emph{arXiv preprint arXiv:2503.05379}, 2025{\natexlab{a}}.

\bibitem[Zhao et~al.(2025{\natexlab{b}})Zhao, Zhu, Sun, and
  Zhang]{zhao2025unsupervised}
Kesen Zhao, Beier Zhu, Qianru Sun, and Hanwang Zhang.
\newblock Unsupervised visual chain-of-thought reasoning via preference
  optimization.
\newblock In \emph{ICCV}, 2025{\natexlab{b}}.

\bibitem[Zhao et~al.(2026)Zhao, Zhu, Zhou, Zhu, Yue, and Zhang]{zhao2026nvcot}
Kesen Zhao, Beier Zhu, Junbao Zhou, Xingyu Zhu, Zhongqi Yue, and Hanwang Zhang.
\newblock {Thinking with Images as Continuous Actions: Numerical Visual
  Chain-of-Thought}.
\newblock In \emph{NIPS}, 2026.

\end{thebibliography}
}

% Append the supplementary material while keeping its source files separate.
\clearpage
\twocolumn[{\centering\Large\bfseries\color{reportpurple} Appendix\par\vspace{10pt}}]
\appendix
\numberwithin{equation}{section}
\makeatletter
\setlength{\@dblfptop}{0pt}
\setlength{\@dblfpsep}{14pt}
\setlength{\@dblfpbot}{0pt plus 1fil}
\makeatother
\section{Dataset construction}
\label{app:data-prompts}

This section details the construction of \ourbench, including sample curation, audiovisual annotation, and human verification.

\tcbset{dataprompt/.style={
  listing only,
  fonttitle=\large\bfseries,
  coltitle=white,
  colbacktitle=promptblue,
  colframe=promptblue,
  colback=promptbackground,
  boxrule=0.7pt,
  arc=2.5mm,
  left=11pt,
  right=11pt,
  top=9pt,
  bottom=9pt,
  toptitle=5pt,
  bottomtitle=5pt,
  listing options={
    basicstyle=\fontsize{8.5}{10}\selectfont\ttfamily,
    columns=fullflexible,
    keepspaces=true,
    showstringspaces=false,
    breaklines=true,
    breakatwhitespace=true,
    breakindent=0pt,
    aboveskip=0pt,
    belowskip=0pt
  }
}}

\subsection{Sample curation and primitive extraction}
\label{app:primitive-curation}

\noindent\textbf{Sample curation and primitive extraction.}
We curate the training and test splits of \ourbench~from MER-Caption+ ~\cite{lian2025affectgpt} and OV-MERD+~\cite{lian2025affectgpt}, respectively. Notably, the emotion rationales in these datasets contain descriptions that are irrelevant to emotional states, inconsistent with the actual audiovisual content, or provide insufficient support for the target emotions. 
Thus, we first decompose each rationale into short visual and acoustic cues using Qwen3~\cite{bai2025qwen3vl} with the prompt in Fig.~\ref{fig:app-data-extraction-prompt}, and then filter the extracted cues using the following criteria:
\begin{itemize}
    \item \textit{Emotion Relevance.} Remove cues unrelated to the person's emotional state. For example, \textit{woman in a hat} describes appearance rather than emotional evidence.
    \item \textit{Evidence Accuracy.} Remove cues that are inconsistent with the actual audiovisual content. For example, descriptions such as \textit{laughing} or \textit{jaw dropping} are removed when the person's mouth remains closed.
    \item \textit{Emotion Consistency.} Remove samples whose cues are inconsistent with or provide insufficient support for the target emotion. For example, a sample labeled \textit{anger} is excluded when its cues exclusively describe \textit{smiling} and \textit{relaxed expressions}.
    
\end{itemize}
The first criterion is applied using the filtering prompt in Fig.~\ref{fig:app-emotion-filter-prompt}, while the latter two rely on human review.

\par\smallskip\noindent\begin{minipage}{\columnwidth}
\centering
\begin{tcblisting}{dataprompt,
  fonttitle=\normalsize\bfseries,
  title={Emotion Relevance Filtering Prompt}}
Determine if the following evidence is related to human emotions or emotional states.
Answer with only 'YES' or 'NO'.
Evidence: {evidence}
Answer:
\end{tcblisting}
\captionof{figure}{Prompt for emotional relevance.}
\label{fig:app-emotion-filter-prompt}
\end{minipage}\par\smallskip

\begin{figure*}[!t]
\centering
\begin{minipage}{0.98\textwidth}
\begin{tcblisting}{dataprompt,
  title={Primitive Extraction Prompt}}
Extract atomic visual and audio evidence from the description that can be grounded with bounding boxes or timestamps.
Output JSON only:
{
"visual": [],
"audio": []
}
Rules:
- Visual:
- Short, atomic phrases that can be grounded with bounding boxes
- Must be physically observable (no interpretation or reasoning)
- Including but not limited to:
    - facial expressions (e.g., smiling, frowning, raised eyebrows, joyful expression)
    - body movements (e.g., head nodding, hand waving, leaning forward)
    - object interactions and visible actions
- Audio:
- Short, atomic phrases that can be grounded with timestamps
- No interpretation or reasoning
- Including but not limited to:
    - spoken words or subtitles (exact or paraphrased text)
    - emotional tone (e.g., angry tone, calm tone)
    - loudness (e.g., loud, soft)
    - pauses/silence
    - pitch (e.g., high-pitched, low-pitched)
    - speaking rate (e.g., fast, slow)
- Keep all entries minimal, concrete, and directly alignable with signal (frame or time)
- Do NOT return empty arrays unless absolutely no valid evidence exists in the description
Description: {description}
\end{tcblisting}
\end{minipage}
\caption{Prompt for extracting visual and audio cues from emotion descriptions.}
\label{fig:app-data-extraction-prompt}
\end{figure*}

\subsection{Audiovisual annotation}
\label{app:primitive-annotation}

\noindent\textbf{Visual temporal grounding.} For each sampled frame, we record its timestamp and use Py-Feat~\cite{cheong2021pyfeat} to extract the facial action unit (AU) scores.
AUs are a widely used system for describing facial muscle movements, with each AU corresponding to a specific muscle or group of muscles. Py-Feat~\cite{cheong2021pyfeat} is a state-of-the-art tool for AUs. Based on these AU definitions, we formulate cue-specific rules shown in Fig.~\ref{fig:app-grounding-mappings} (a). Each cue description is then mapped to the corresponding rule through synonym matching. We check the AU score of each sampled frame against the threshold and use the timestamps of the first and last frames above the threshold to determine the visual primitive's temporal interval. For example, \textit{raised brows} maps to the inner and outer brow raisers (AU01 and AU02). Sampled frames with AU scores $>0.5$ define candidate temporal intervals for \textit{raised brows}, bounded by the timestamps of the first and last frames.
For $\mathsf{body}$ cues, Qwen3-VL~\cite{bai2025qwen3vl} receives the video and a target description and returns candidate start and end times, using the prompt in Fig.~\ref{fig:app-body-localization-prompt}.

\par\smallskip\noindent\begin{minipage}{\columnwidth}
\centering
\begin{tcblisting}{dataprompt,
  fonttitle=\normalsize\bfseries,
  title={Body Action Localization Prompt}}
Body action: {target}. Output ONLY a JSON array of time intervals: [[start_sec, end_sec], ...]. No explanation. If the action does not occur, output [].
\end{tcblisting}
\captionof{figure}{Qwen3-VL prompt for localizing $\mathsf{body}$ cues in time.}
\label{fig:app-body-localization-prompt}
\end{minipage}\par\smallskip

\noindent\textbf{Visual spatial grounding.} We use MediaPipe~\cite{lugaresi2019mediapipe} to localize visual primitives. MediaPipe provides landmark models that estimate the image coordinates of facial features, body joints, and hand joints. For facial cues, we group facial landmark indices into subsets according to the visual primitive categories and store these mappings in a dictionary in Fig.~\ref{fig:app-grounding-mappings} (b). Given a visual primitive, we match its description to a category, then use the dictionary to retrieve the corresponding landmarks in the selected frame. For example, \textit{raised brows} maps to the $\mathsf{brows}$ category and retrieves ten landmarks spanning both eyebrows. We obtain the bounding box by taking the minimum and maximum coordinates across the selected landmarks. For $\mathsf{body}$ cues, including hand movements, we use the corresponding pose and hand landmarks.

\noindent\textbf{Audio temporal grounding.} Drawing on prior work on acoustic feature extraction~\cite{eyben2010opensmile}, we extract features with openSMILE~\cite{eyben2010opensmile} and apply the cue-specific rules in Fig.~\ref{fig:app-grounding-mappings} (c) to propose intervals. We use voicing transition density for $\mathsf{rate}$, F0 and its slope for $\mathsf{pitch}$, and loudness for $\mathsf{volume}$. Low-voicing intervals with peaks on both sides provide candidates for pauses. For example, we locate \textit{high-pitched speech} by selecting intervals where F0 reaches the 75th percentile of the sample's voiced frames. For speech-related cues, word-level timestamps from the Qwen3-ASR forced aligner~\cite{shi2026qwen3asr} guide boundary correction. A start boundary inside a word moves to its onset, and an end boundary inside a word moves to its offset.
For cues without a feature-based proposal, including changes in $\mathsf{voice\,quality}$, $\mathsf{vocal\,events}$ such as laughter or sobbing, and $\mathsf{affective\,tone}$, annotators listen to the audio and mark the onset and offset of each cue. 

\newcommand{\megMappingAURules}[1]{%
\begin{tcolorbox}[nobeforeafter,coltitle=white,colbacktitle=promptblue,colframe=promptblue,colback=promptbackground,boxrule=0.7pt,arc=2.5mm,left=9pt,right=9pt,top=7pt,bottom=7pt,toptitle=5pt,bottomtitle=5pt,fonttitle=\normalfont\normalsize\bfseries,fontupper=\normalfont\normalsize,title={(a) AU mapping rules},#1]
\noindent\textbf{Face.}\par
\noindent\quad AU06 $\rightarrow$ cheek raise.\par
\noindent\quad AU06 $\lor$ AU14 $\rightarrow$ puffed cheeks.\par
\noindent\quad AU09 $\rightarrow$ nose wrinkling.\par
\noindent\quad AU11 $\rightarrow$ nasolabial fold.\par
\smallskip
\noindent\textbf{Brows.}\par
\noindent\quad AU01 $\rightarrow$ inner brow raise.\par
\noindent\quad AU02 $\rightarrow$ outer brow raise.\par
\noindent\quad AU01 $\lor$ AU02 $\rightarrow$ raised brows.\par
\noindent\quad AU04 $\rightarrow$ furrowed brows.\par
\smallskip
\noindent\textbf{Gaze.}\par
\noindent\quad AU05 $\lor$ AU07 $\rightarrow$ wide eyes.\par
\noindent\quad AU07 $\rightarrow$ lid tightening.\par
\noindent\quad AU07 $\lor$ AU06 $\rightarrow$ squinting.\par
\noindent\quad AU43 $\rightarrow$ closed eyes.\par
\smallskip
\noindent\textbf{Smile.}\par
\noindent\quad AU06 $\lor$ AU12 $\rightarrow$ smile.\par
\noindent\quad AU12  $\rightarrow$ slight smile.\par
\noindent\quad AU06 $\land$ AU12 $\rightarrow$ duchenne smile.\par
\noindent\quad AU14 $\rightarrow$ dimple.\par
\noindent\quad AU12 $\rightarrow$ lip corner pulling.\par
\smallskip
\noindent\textbf{Mouth.}\par
\noindent\quad AU15 $\lor$ AU17 $\rightarrow$ downturned mouth.\par
\noindent\quad AU15 $\rightarrow$ lip corner depression.\par
\noindent\quad AU17 $\rightarrow$ chin raise.\par
\noindent\quad AU20 $\rightarrow$ lip stretching.\par
\noindent\quad AU23 $\lor$ AU24 $\rightarrow$ lip tightening.\par
\noindent\quad AU24 $\rightarrow$ lip pressing.\par
\noindent\quad AU28 $\rightarrow$ lip sucking.\par
\noindent\quad AU10 $\rightarrow$ upper lip raise.\par
\quad AU25 $\lor$ AU26 $\rightarrow$ open mouth.\par
\noindent\quad AU25 $\land$ AU26 $\rightarrow$ jaw drop.\par
\noindent\quad AU25 $\rightarrow$ parted lips.\par
\end{tcolorbox}%
}

\newcommand{\megMappingFacePoints}[1]{%
\begin{tcolorbox}[nobeforeafter,coltitle=white,colbacktitle=promptblue,colframe=promptblue,colback=promptbackground,boxrule=0.7pt,arc=2.5mm,left=9pt,right=9pt,top=7pt,bottom=7pt,toptitle=5pt,bottomtitle=5pt,fonttitle=\normalfont\normalsize\bfseries,fontupper=\normalfont\normalsize,title={(b) MediaPipe region mapping},#1]
\noindent\textbf{Face.}\par
{\leftskip=1em\relax\noindent Face Landmarker indices 0--467.\par}\smallskip
\noindent\textbf{Brows.}\par
{\leftskip=1em\relax\noindent \{70, 63, 105, 66, 107, 336, 296, 334, 293, 300\}.\par}\smallskip
\noindent\textbf{Gaze.}\par
{\leftskip=1em\relax\noindent Left eye: \{33, 7, 163, 144, 145, 153, 154, 155, 133, 246, 161, 160, 159, 158, 157, 173\}.\par}
{\leftskip=1em\relax\noindent Right eye: \{362, 382, 381, 380, 374, 373, 390, 249, 263, 466, 388, 387, 386, 385, 384, 398\}.\par}\smallskip
\noindent\textbf{Smile.}\par
{\leftskip=1em\relax\noindent Mouth: \{61, 84, 17, 314, 405, 320, 307, 375, 321, 308, 324, 318, 402, 317, 14, 87, 178, 88, 95, 78, 191, 80, 81, 82, 13, 312, 311, 310, 415\}.\par}
\smallskip\noindent\textbf{Mouth.}\par
{\leftskip=1em\relax\noindent Upper lip: \{61, 185, 40, 39, 37, 0, 267, 269, 270, 409, 291\}.\par}
{\leftskip=1em\relax\noindent Lower lip: \{61, 146, 91, 181, 84, 17, 314, 405, 321, 375, 291\}.\par}\smallskip
\noindent\textbf{Body.}\par
{\leftskip=1em\relax\noindent Pose Landmarker: 33 points (0--32). Hand Landmarker: 21 points per hand (0--20).\par}

\end{tcolorbox}%
}

\newcommand{\megMappingAudioRules}[1]{%
\begin{tcolorbox}[nobeforeafter,coltitle=white,colbacktitle=promptblue,colframe=promptblue,colback=promptbackground,boxrule=0.7pt,arc=2.5mm,left=9pt,right=9pt,top=7pt,bottom=7pt,toptitle=5pt,bottomtitle=5pt,fonttitle=\normalfont\normalsize\bfseries,fontupper=\normalfont\normalsize,title={(c) Acoustic cue mapping},#1]
\noindent\textbf{Rate.}\par
{\leftskip=1em\relax\noindent Voicing transition density. Fast $\geq$ 75\%, slow $\leq$ 25\%.\par}\smallskip
\noindent\textbf{Pitch.}\par
{\leftskip=1em\relax\noindent F0. High $\geq$ 75\%, low $\leq$ 25\%.\par
\noindent F0 slope. Rising $>4$, falling $<-4$ semitones/s.\par}\smallskip
\noindent\textbf{Volume.}\par
{\leftskip=1em\relax\noindent Loudness. Loud $\geq$ 70\%, quiet $\leq$ 30\%.\par}\smallskip
\noindent\textbf{Vocal events.}\par
{\leftskip=1em\relax\noindent Low voicing for at least 0.2\,s, with a peak $\geq0.4$ on each side.\par}
\end{tcolorbox}%
}

\newsavebox{\megMappingAUBox}
\newsavebox{\megMappingFaceBox}
\newsavebox{\megMappingAudioBox}
\newlength{\megMappingLeftWidth}
\newlength{\megMappingRightWidth}
\newlength{\megMappingHeight}
\newlength{\megMappingAudioHeight}
\newlength{\megMappingGap}
\begin{figure*}[!t]
\centering
\setlength{\megMappingLeftWidth}{0.405\textwidth}
\setlength{\megMappingRightWidth}{0.583\textwidth}
\setlength{\megMappingGap}{4pt}
\sbox{\megMappingAUBox}{\begin{minipage}{\megMappingLeftWidth}\megMappingAURules{}\end{minipage}}
\sbox{\megMappingFaceBox}{\begin{minipage}{\megMappingRightWidth}\megMappingFacePoints{}\end{minipage}}
\sbox{\megMappingAudioBox}{\begin{minipage}{\megMappingRightWidth}\megMappingAudioRules{}\end{minipage}}
\setlength{\megMappingHeight}{\dimexpr\ht\megMappingFaceBox+\dp\megMappingFaceBox+\ht\megMappingAudioBox+\dp\megMappingAudioBox+\megMappingGap\relax}
\ifdim\dimexpr\ht\megMappingAUBox+\dp\megMappingAUBox\relax>\megMappingHeight
  \setlength{\megMappingHeight}{\dimexpr\ht\megMappingAUBox+\dp\megMappingAUBox\relax}
\fi
\setlength{\megMappingAudioHeight}{\dimexpr\megMappingHeight-\ht\megMappingFaceBox-\dp\megMappingFaceBox-\megMappingGap\relax}
\begin{subfigure}[t]{\megMappingLeftWidth}
\vspace{0pt}
\phantomsubcaption\label{fig:app-au-mapping}
\noindent\megMappingAURules{height=\megMappingHeight}
\end{subfigure}\hfill
\begin{minipage}[t]{\megMappingRightWidth}
\vspace{0pt}
\noindent\begin{subfigure}[t]{\linewidth}
\phantomsubcaption\label{fig:app-mediapipe-mapping}
\noindent\megMappingFacePoints{}
\end{subfigure}\par
\nointerlineskip\vskip\megMappingGap
\noindent\begin{subfigure}[t]{\linewidth}
\phantomsubcaption\label{fig:app-acoustic-mapping}
\noindent\megMappingAudioRules{height=\megMappingAudioHeight}
\end{subfigure}
\end{minipage}
\caption{Facial action unit rules, MediaPipe landmarks, and acoustic features used to ground emotion cues.}
\label{fig:app-grounding-mappings}
\end{figure*}

\subsection{Human verification and correction}
\label{app:primitive-verification}

We recruit six annotators to verify and correct annotations in both splits of \ourbench. For each sample, the annotator sees the video and audio, the emotion labels, and the proposed cue descriptions, temporal intervals, and visual bounding boxes. The annotator verifies the descriptions, temporal intervals, and bounding-boxes.

\begin{itemize}
  \item \textit{Semantic verification.} The annotator first checks whether each description identifies a cue from the intended person and modality. They revise inaccurate descriptions and remove cues that the audiovisual input does not support. When visual and acoustic cues suggest different emotions, they verify each cue in its own modality and check whether the reference emotion labels are consistent with the overall emotional content.
  \item \textit{Temporal verification.} The annotator then replays each proposed interval and its surrounding context to correct the onset and offset, consulting word-level timestamps for speech-related cues. 
  \item \textit{Spatial verification.} For each visual cue, the annotator inspects the key frame of the corrected interval and adjusts the bounding-box if it misses the cue, includes an unrelated region, or covers the wrong person. 
\end{itemize}

\section{Evaluation protocol details}
\label{app:evaluation-protocol}

\subsection{Primitive matching}
\label{app:semantic-matching}
\ourbench~evaluates the predicted emotion labels and the grounding of emotion primitives. The order and number of primitives may vary between a prediction and the ground-truth, and the same cue may be described in different words. We therefore first establish a matching between predicted primitive descriptions with ground-truth, then measure spatiotemporal grounding on the resulting pairs. 

For each sample, we parse the predicted primitives into descriptions, modalities, temporal intervals, and, for visual cues, bounding boxes. We match visual and audio primitives separately. Within either modality, let $\hat{\mathcal E}=\{\hat e_i\}_{i=1}^{N_{\mathrm{p}}}$ and $\mathcal E^{\mathrm{GT}}=\{e_j^{\mathrm{GT}}\}_{j=1}^{N_{\mathrm{gt}}}$ denote the resulting predictions and the annotated primitives.
We encode the predicted description $\hat d_i$ and the reference description $d_j$ with Qwen3-Embedding-0.6B~\cite{zhang2025qwenembedding}, using last-token pooling to obtain one vector per description. Writing $\phi$ for the encoder and pooling operation, we compute $s_{ij}=\cos(\phi(\hat d_i),\phi(d_j))$ as the assignment cost.

% Queue the emotion wheels before the prompt float, reserving the prompt's number.
\stepcounter{figure}
\begin{figure*}[!t]
\centering
\begin{subfigure}[t]{0.19\textwidth}
  \centering
  \includegraphics[width=\linewidth]{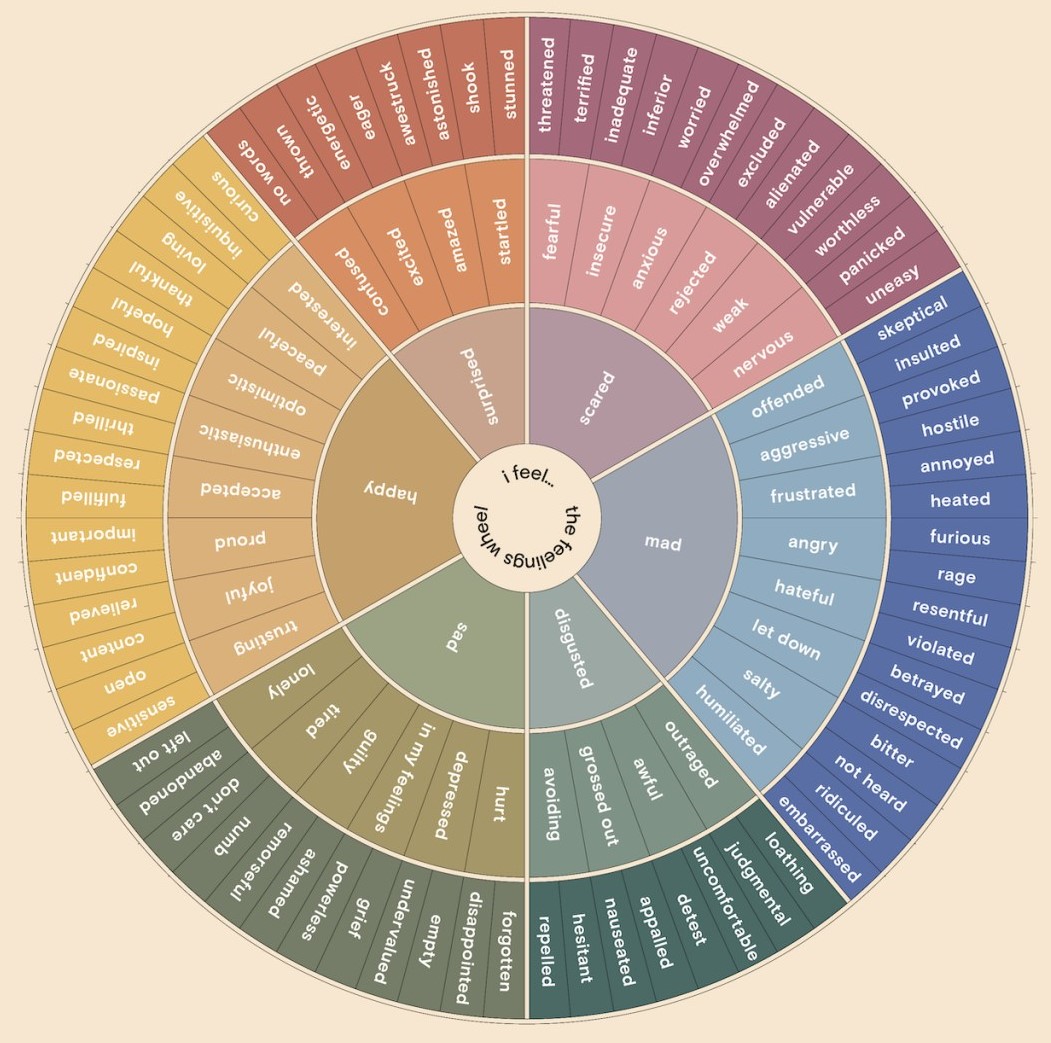}
  \caption{W1}
\end{subfigure}\hfill
\begin{subfigure}[t]{0.19\textwidth}
  \centering
  \includegraphics[width=\linewidth]{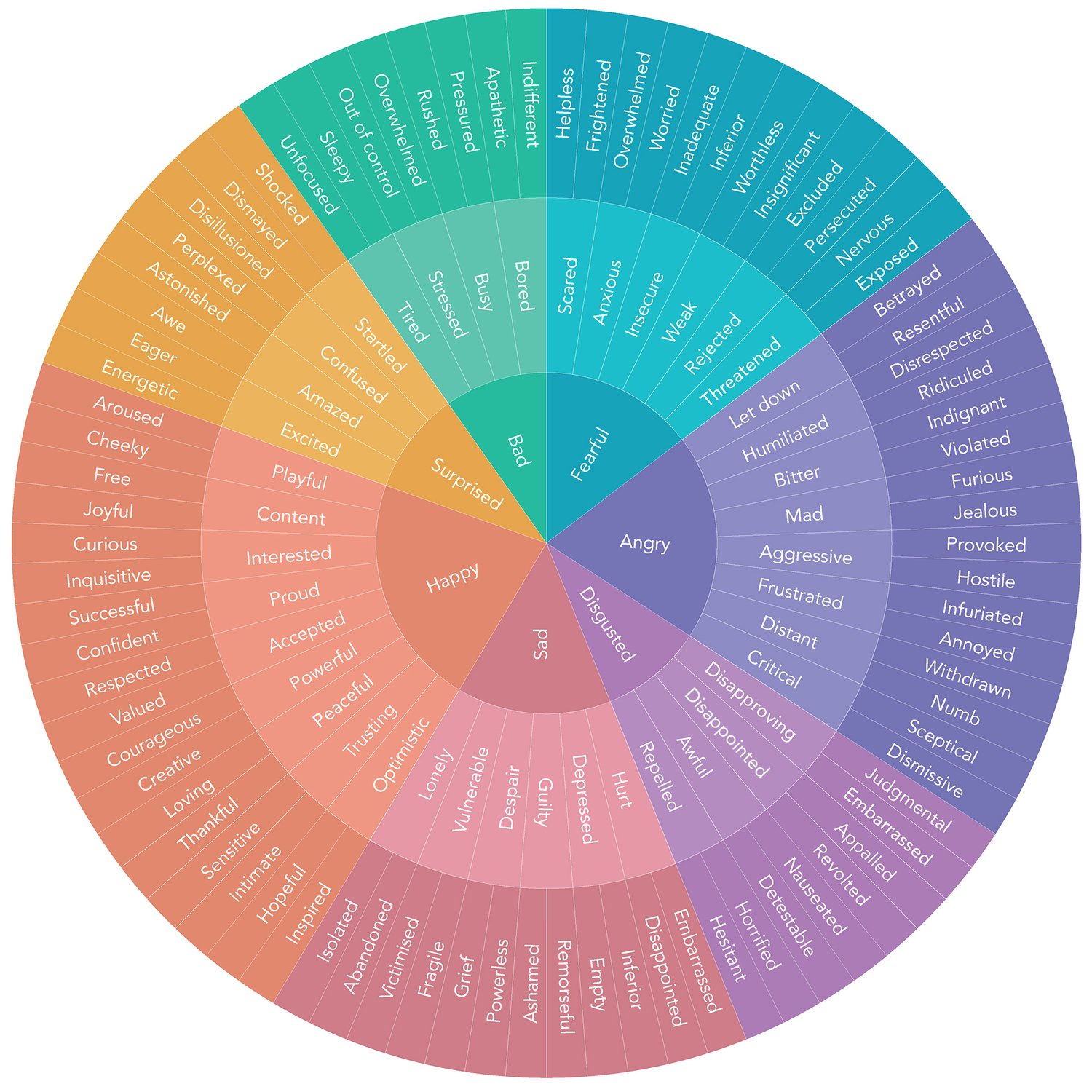}
  \caption{W2}
\end{subfigure}\hfill
\begin{subfigure}[t]{0.19\textwidth}
  \centering
  \includegraphics[width=\linewidth]{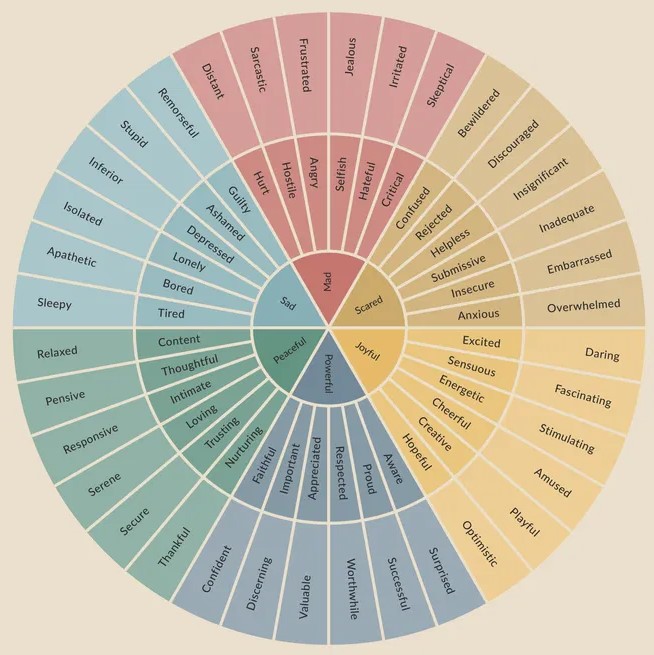}
  \caption{W3}
\end{subfigure}\hfill
\begin{subfigure}[t]{0.19\textwidth}
  \centering
  \includegraphics[width=\linewidth]{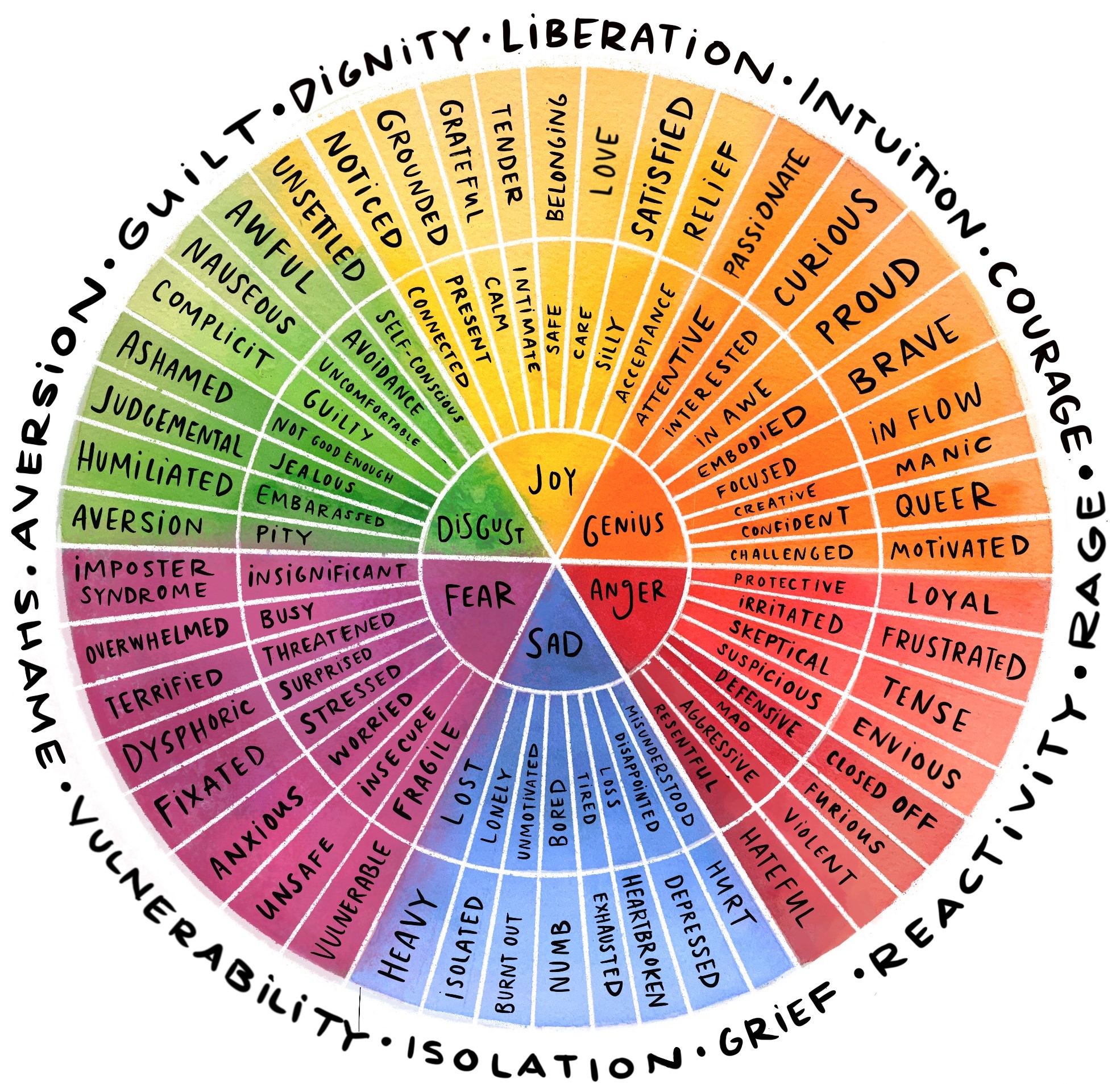}
  \caption{W4}
\end{subfigure}\hfill
\begin{subfigure}[t]{0.19\textwidth}
  \centering
  \includegraphics[width=\linewidth]{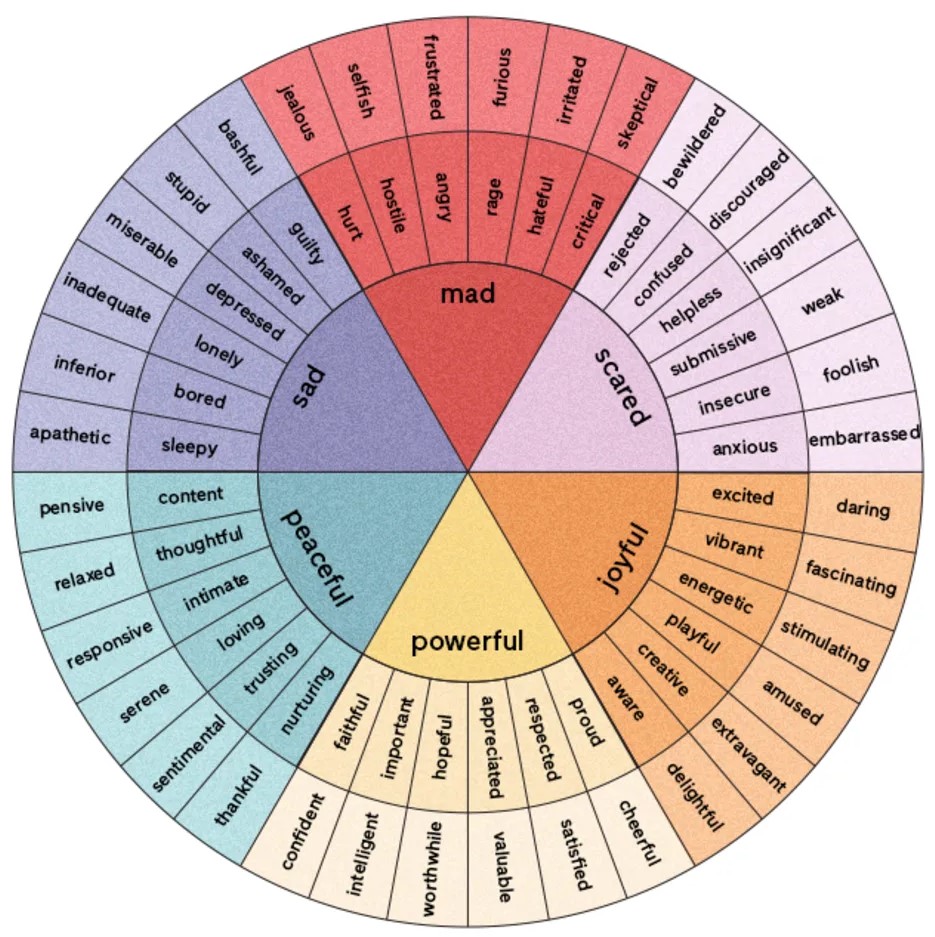}
  \caption{W5}
\end{subfigure}
\caption{Five emotion wheels used by MER-UniBench~\cite{lian2025affectgpt}.}
\label{fig:app-emotion-wheels}
\end{figure*}

\addtocounter{figure}{-2}

Notably, some predictions have no corresponding annotated primitive. Following the dummy-column construction~\cite{chen2023ascending}, we append $N_{\mathrm{p}}$ columns representing the option to leave a prediction unmatched. Each has the same fixed cost $\lambda=0.4$. The augmented matrix has $N_{\mathrm{p}}$ rows and $N_{\mathrm{gt}}+N_{\mathrm{p}}$ columns, with entries
\begin{equation}
C_{ij}=
\begin{cases}
1-s_{ij}, & 1\leq j\leq N_{\mathrm{gt}},\\
\lambda, & N_{\mathrm{gt}}<j\leq N_{\mathrm{gt}}+N_{\mathrm{p}}.
\end{cases}
\label{eq:app-matching-cost}
\end{equation}
The $N_{\mathrm{p}}$ dummy columns allow every prediction to remain unmatched if needed. A real pair with cost greater than $\lambda$ cannot improve the assignment, since its prediction can be assigned to an unused dummy at lower cost.
Following the bipartite assignment formulation, we minimize the total cost over assignments:
\begin{equation}
\hat\sigma=
\operatorname*{arg\,min}_{\sigma}
\sum_{i=1}^{N_{\mathrm{p}}} C_{i,\sigma(i)},
\label{eq:app-hungarian-matching}
\end{equation}
where $\sigma$ maps prediction rows to distinct columns of $C$. We solve this assignment with the Hungarian algorithm~\cite{carion2020detr}.  We retain the pairs $(\hat e_i,e_{\hat\sigma(i)}^{\mathrm{GT}})$ with $\hat\sigma(i)\leq N_{\mathrm{gt}}$ for grounding scoring. A prediction assigned to a dummy remains unmatched. 
Then we compute answer accuracy, grounding metrics, and spatiotemporal faithfulness as defined in \S\ref{sec:meg-evaluation}.

\subsection{Inference prompt for \ourbench}
\label{app:inference-prompts}

Fig.~\ref{fig:app-meg-inference-prompt} provides the prompt used for \ourbench. It requests audiovisual primitives, their temporal intervals and visual regions, a joint explanation, and open-vocabulary emotion labels.

\renewcommand{\dblfloatpagefraction}{0.50}
\begin{figure*}[!p]
\centering
\begin{minipage}{0.98\textwidth}
\begin{tcblisting}{
  listing only,
  title={Prompt for \ourbench},
  fonttitle=\large\bfseries,
  coltitle=white,
  colbacktitle=promptblue,
  colframe=promptblue,
  colback=promptbackground,
  boxrule=0.7pt,
  arc=2.5mm,
  left=11pt,
  right=11pt,
  top=9pt,
  bottom=9pt,
  toptitle=5pt,
  bottomtitle=5pt,
  listing options={
    basicstyle=\fontsize{8.5}{10}\selectfont\ttfamily,
    columns=fullflexible,
    keepspaces=true,
    showstringspaces=false,
    breaklines=true,
    breakatwhitespace=true,
    breakindent=0pt,
    aboveskip=0pt,
    belowskip=0pt
  }
}
Analyze the video and audio to identify all supported emotional states of the primary speaker. Provide observable evidence that supports your answer and a short explanation combining that evidence.

Return one self-contained valid JSON object, without markdown, comments, placeholders or ellipses. Use these keys:
{
  "instances": [
    {
      "instance_name": "short description identifying the speaker",
      "evidences": [
        {
          "modality": "visual or audio",
          "evidence_start_time": "numeric seconds",
          "evidence_end_time": "numeric seconds",
          "evidence_rationale": "concise description of one observable clue",
          "bboxes_in_time_range": "timestamp-to-box object for visual evidence; empty object for audio"
        }
      ]
    }
  ],
  "reasoning": "short coherent explanation linking the evidence to the emotions",
  "emotions": ["English emotion words"]
}

Replace every template value with your observations; start/end times must be JSON numbers, not strings. Times are seconds from the original clip start, with decimal precision when needed. Each interval must satisfy 0 <= start < end <= clip duration.

For VISUAL evidence, give at least one bounding box and indicate which time it refers to within the evidence interval. A timestamp-to-box object is recommended, but a clearly interpretable alternative representation is acceptable; you do not need a box for every second. Prefer [x_min, y_min, x_max, y_max] corner coordinates on a 0-1000 full-frame scale, from top-left (0,0) to bottom-right (1000,1000). Decimal coordinates are acceptable. If you use another coordinate format or scale, explicitly state it alongside the boxes (for pixels, also state the frame width and height). Do not mix formats or scales silently. Tightly enclose the relevant visible body part (eyes, eyebrows, mouth, hand) or body region supporting the clue, not the whole person unless needed. When the subject moves substantially, additional boxes at different times are useful but not mandatory.

For AUDIO evidence, use the same start/end and rationale fields but set bboxes_in_time_range to {}. Describe acoustic clues such as pitch, volume, pace, vocal tension, laughter or sighs, not merely the words spoken.

Identify multiple distinct visual and audio clues across the clip. When supported, include at least two visual clues and two audio clues, covering changes over time where present. Do not invent evidence, duplicate a clue or split an observation just to meet a count. The reasoning must explain how the clues jointly support the emotions rather than just repeat a list. Emotions are open vocabulary, not restricted to basic categories. Do not output special think/answer/evidence tags.
\end{tcblisting}
\end{minipage}
\caption{Prompt for \ourbench.}
\label{fig:app-meg-inference-prompt}
\end{figure*}

\stepcounter{figure}

\section{Task details}
\label{app:emotion-tasks}

Following MER-UniBench~\cite{lian2025affectgpt}, we evaluate nine datasets spanning sentiment analysis, basic emotion recognition, and fine-grained emotion recognition. Each task evaluates the model's open-vocabulary emotion-label list $Y$ for an individual sample. Scores are percentages, and their nine-dataset mean weights each dataset equally.

\subsection{Emotion-label normalization}
\label{app:emotion-normalization}

We normalize word forms and synonyms using the MER-UniBench procedure~\cite{lian2025affectgpt}: first normalize morphological variants, then merge synonyms, and finally group labels using an emotion wheel. For wheel $k$, write the resulting mapping as $G_k=G_{\mathrm{wheel},k}\circ G_{\mathrm{syn}}\circ G_{\mathrm{form}}$. We use the five reference wheels shown in Fig.~\ref{fig:app-emotion-wheels}, so $K=5$. Each mapping returns a set, removing duplicate labels after normalization. Labels without a valid mapping are omitted.

For sample $i$, let $Y_i$ and $Y_i^{*}$ denote the predicted and reference emotion sets. Their normalized forms are $S_{ik}=G_k(Y_i)$ and $T_{ik}=G_k(Y_i^{*})$. For each wheel, $\mathcal D_k$ contains evaluated samples with nonempty normalized references, and $N_k=|\mathcal D_k|$. Empty normalized predictions receive zero precision and recall.

\subsection{Fine-grained emotion recognition}
\label{app:fine-grained-emotion}

Fine-grained recognition predicts multiple emotion descriptors drawn from an open vocabulary. We evaluate it on OV-MERD+~\cite{lian2025affectgpt}, where a sample may have several reference labels. The benchmark reports emotion-wheel F1 (EW-F1), which compares predicted and reference sets after normalization.

For each wheel, we first average set precision and recall across samples:
\begin{equation}
\begin{aligned}
 P_k&=\frac{1}{N_k}\sum_{i\in\mathcal D_k}
 \frac{|S_{ik}\cap T_{ik}|}{|S_{ik}|},\\
 R_k&=\frac{1}{N_k}\sum_{i\in\mathcal D_k}
 \frac{|S_{ik}\cap T_{ik}|}{|T_{ik}|}.
\end{aligned}
\label{eq:app-ew-pr}
\end{equation}
% Queue the full-width Appendix D table early enough for the following text page.
\begin{table*}[!t]
\centering
\captionsetup{font=small,skip=5pt,justification=raggedright,singlelinecheck=false}
\caption{Training-stage ablations across three backbones. \textbf{Bold} marks the best score within each backbone.}
\label{tab:app-backbone-ablation}
\rmfamily\fontsize{9}{11}\selectfont
\setlength{\tabcolsep}{2pt}
\renewcommand{\arraystretch}{1.0}
\begin{tabularx}{\textwidth}{@{}l*{8}{>{\centering\arraybackslash}X}@{}}
\toprule
\multirow{2}{*}{Setting} & \multicolumn{4}{c}{MER-UniBench} & \multicolumn{4}{c}{\ourbench} \\
\cmidrule(lr){2-5}\cmidrule(lr){6-9}
& Senti. & Basic & Fine & Mean & Acc. & tIoU & sIoU & Faithful \\
\midrule
\rowcolor[RGB]{242,244,248}
\multicolumn{9}{c}{\textbf{Qwen2.5-Omni-3B}} \\
Baseline & 54.02 & 38.50 & 40.55 & 45.63 & 23.95 & 26.07 & 8.41 & 0.65 \\
\quad + SFT & 76.35 & 48.53 & 54.56 & 61.56 & 49.51 & 54.01 & \textbf{30.75} & 16.83 \\
\quad + \ourmethod~(w/o $\mathds{1}[\mathcal{E} \neq \varnothing]$) & \textbf{85.55} & 74.86 & 64.51 & 78.46 & 65.37 & \textbf{57.09} & 20.83 & 24.60 \\
\quad + \ourmethod~(w/o $t_{\mathrm{key}}$) & 84.82 & 74.92 & \textbf{65.45} & 78.27 & \textbf{67.31} & 56.33 & 19.66 & 25.24 \\
\rowcolor{tabhighlight}
\quad + \ourmethod & 85.39 & \textbf{77.50} & 65.01 & \textbf{79.62} & \textbf{67.31} & 55.75 & 30.59 & \textbf{25.57} \\
\midrule
\rowcolor[RGB]{242,244,248}
\multicolumn{9}{c}{\textbf{Qwen2.5-Omni-7B}} \\
Baseline & 61.49 & 42.46 & 36.91 & 50.30 & 43.69 & 24.06 & 9.06 & 1.29 \\
\quad + SFT & 80.15 & 55.30 & 55.86 & 66.40 & 52.43 & 52.94 & 33.67 & 20.39 \\
\rowcolor{tabhighlight}
\quad + \ourmethod & \textbf{86.71} & \textbf{79.86} & \textbf{66.60} & \textbf{81.43} & \textbf{73.79} & \textbf{55.14} & \textbf{36.03} & \textbf{23.62} \\
\midrule
\rowcolor[RGB]{242,244,248}
\multicolumn{9}{c}{\textbf{MiniCPM-o 4.5-9B}} \\
Baseline & 75.88 & 59.42 & 50.93 & 65.80 & 51.13 & 31.79 & 7.83 & 2.59 \\
\quad + SFT & 75.91 & 51.06 & 54.05 & 62.44 & 47.57 & 52.25 & \textbf{27.60} & 15.86 \\
\rowcolor{tabhighlight}
\quad + \ourmethod & \textbf{83.25} & \textbf{74.17} & \textbf{65.15} & \textbf{77.20} & \textbf{67.64} & \textbf{57.45} & 21.78 & \textbf{23.30} \\
\bottomrule
\end{tabularx}
\end{table*}

We then compute the harmonic mean within each wheel and average across wheels:
\begin{equation}
 \mathrm{EW\text{-}F1}=\frac{1}{K}\sum_{k=1}^{K}
 \frac{2P_kR_k}{P_k+R_k},
\label{eq:app-ew-f1}
\end{equation}
where a zero denominator contributes zero. This dataset score aggregates precision and recall before taking their harmonic mean. 

\subsection{Basic emotion recognition}
\label{app:basic-emotion}

Basic emotion recognition assigns a sample to a predefined category. We evaluate MER23~\cite{lian2023mer}, MER24~\cite{lian2024mer}, MELD~\cite{poria2019meld}, and IEMOCAP~\cite{busso2008iemocap}. Each sample has a single reference label, while our generative model may predict several emotion words. Following MER-UniBench, we report hit rate (HIT), which checks whether the normalized prediction covers the reference category. With the normalization above, $T_{ik}$ is a singleton and
\begin{equation}
 \mathrm{HIT}=\frac{1}{K}\sum_{k=1}^{K}\frac{1}{N_k}
 \sum_{i\in\mathcal D_k}\mathbf 1[T_{ik}\subseteq S_{ik}].
\label{eq:app-hit}
\end{equation}
A prediction receives credit when it includes the reference emotion after mapping. Additional predicted categories do not reduce this score.

\subsection{Sentiment analysis}
\label{app:sentiment}

Sentiment analysis identifies positive or negative polarity. We evaluate CMU-MOSI~\cite{zadeh2016mosi}, CMU-MOSEI~\cite{zadeh2018mosei}, CH-SIMS~\cite{yu2020sims}, and CH-SIMSv2~\cite{liu2022simsv2}. Following MER-UniBench, samples with zero-valued reference sentiment are excluded. Positive and negative reference scores define the two evaluation classes.

The evaluation pipeline converts predicted emotion words into sentiment labels with Qwen2.5-7B-Instruct, following the benchmark's multi-step protocol~\cite{lian2025affectgpt}. The mapping selects from positive, negative, and neutral. For binary scoring, positive is mapped to the positive class and the remaining outputs to the negative class, matching the evaluator's greater-than-zero decision rule.

We report weighted-average F1 (WAF), weighting each class F1 by its reference support:
\begin{equation}
 \mathrm{WAF}=\sum_{c\in\{\mathrm{pos},\mathrm{neg}\}}
 \frac{n_c}{N_{\mathrm{sent}}}\frac{2\mathrm{TP}_c}
 {2\mathrm{TP}_c+\mathrm{FP}_c+\mathrm{FN}_c},
\label{eq:app-waf}
\end{equation}
where $n_c$ is the number of reference samples in class $c$, $N_{\mathrm{sent}}$ is the number of evaluated samples after excluding neutral references, and $\mathrm{TP}_c$, $\mathrm{FP}_c$, and $\mathrm{FN}_c$ are the class-specific counts. A class F1 with zero denominator is set to zero.

\section{Additional experimental results}
\label{app:additional-results}

\noindent\textbf{Key timestamp and reward indicator.}
For the 3B model in Table~\ref{tab:app-backbone-ablation}, we ablate the key timestamp $t_{\mathrm{key}}$ and the reward indicator $\mathds{1}[\mathcal{E}\neq\varnothing]$ in Eq.~\eqref{eq:reward} separately. Without $t_{\mathrm{key}}$, we apply the predicted box across the temporal interval $[t_{\mathrm{start}},t_{\mathrm{end}}]$. Without $\mathds{1}[\mathcal{E}\neq\varnothing]$, we remove the indicator in reward during GRPO. Using a single timestamp for the spatial crop yields more precise localization. Cropping across the interval lowers mean sIoU from 30.59\% to 19.66\%, while answer accuracy stays at 67.31\%. Without the indicator, some visual primitives lack a parseable bounding box, contributing to the lower mean sIoU of 20.83\%.

\noindent\textbf{Model size and backbone.}
We compare the baseline, SFT, and full \ourmethod~on Qwen2.5-Omni at 3B and 7B~\cite{xu2025qwen25omni} and on MiniCPM-o 4.5 at 9B~\cite{openbmb2026minicpmo45}. Across all three backbones, the full method improves temporal grounding and faithfulness over SFT. Faithfulness rises from 16.83\% to 25.57\% at 3B, from 20.39\% to 23.62\% at 7B, and from 15.86\% to 23.30\% at 9B. The full method also improves the MER-UniBench mean over SFT on each backbone, with the 7B model reaching the highest mean of 81.43\%. The consistent improvements across Qwen2.5-Omni and MiniCPM-o 4.5 further demonstrate the generalizability of our method across different model architectures.

\section{Implementation details}
\label{app:implementation-details}

\noindent\textbf{Models and training data.}
We initialize Emotion-o3 from Qwen2.5-Omni-\{3B,\,7B\}~\cite{xu2025qwen25omni} and  MiniCPM-o 4.5-9B~\cite{openbmb2026minicpmo45}. Supervised fine-tuning uses the 2,986 human-verified samples in the training split of \ourbench. Reinforcement learning uses the remaining MER-Caption+~\cite{lian2025affectgpt} samples with emotion-label supervision.

\noindent\textbf{Optimization.}
SFT runs for two epochs with a learning rate of $2\times10^{-5}$ and a batch size of 16. During GRPO, we sample four responses per prompt and use 16 rollouts per update. The learning rate is $2\times10^{-6}$, and the KL regularization coefficient is 0.04. Training uses four NVIDIA A800 GPUs.

\noindent\textbf{Rollout execution.}
Following visual overlay~\cite{wu2025numberit}, we overlay a timestamp on each sampled video frame during exploration. We compute the timestamp in seconds by dividing the source frame index by the original frame rate and display it with up to two decimal places. We render it in 40-pixel bold red text with a 2-pixel black outline at the lower-left corner, with 4 pixels of padding. Visual and audio primitives are enclosed in \texttt{<vis\_evi>} and \texttt{</vis\_evi>} for visual cues, and \texttt{<aud\_evi>} and \texttt{</aud\_evi>} for audio cues. 

\noindent\textbf{Format reward.}
We add a format reward of $r_{\mathrm{fmt}}=0.1$ when the exploration output is enclosed in \texttt{<think>} and \texttt{</think>} with at least one parseable primitive, the observation stage returns at least one usable local observation, and the inference output completes an emotion list inside \texttt{<answer>} and \texttt{</answer>}.  If any check fails, the format reward is zero.

\noindent\textbf{Baseline reproduction.}
The AffectGPT~\cite{lian2025affectgpt} evaluation code scores checkpoints from multiple epochs and reports the best score separately for each MER-UniBench dataset. For the AffectGPT$^{\dagger}$ results in Table~\ref{tab:mer-unibench}, we evaluate the publicly released final checkpoint across all nine datasets. For AffectGPT-RL$^{\dagger}$~\cite{lian2026affectgptrl}, we use Qwen2.5-Omni as the backbone and follow the original assignment of training data to the two stages. We use MER-Caption+ for SFT and 1,000 samples from MER2025-OV for GRPO.

\noindent\textbf{Evaluation configuration.}
We use the answer-correctness threshold $\tau_{\mathrm{ans}}=0.6$ and the temporal and spatial thresholds $(\tau_{\mathrm t},\tau_{\mathrm s})=(0.5,0.1)$ for spatiotemporal faithfulness. Semantic matching uses a dummy cost of $\lambda=0.4$. 
\section{Qualitative analysis}
\label{app:qualitative-analysis}

\begin{figure*}[!p]
\vbox to \textheight{%
  \centering
  \vskip 0pt plus 1fil
  \includegraphics[width=\textwidth]{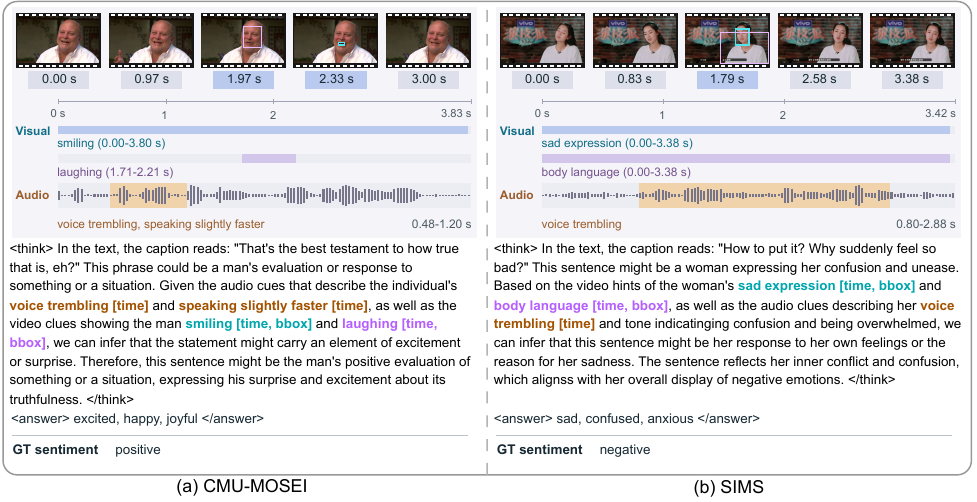}
\caption{Sentiment analysis examples from CMU-MOSEI and SIMS.}
\label{fig:app-case-sentiment}
  \par
  \vskip 16pt plus 2fil
  \includegraphics[width=\textwidth]{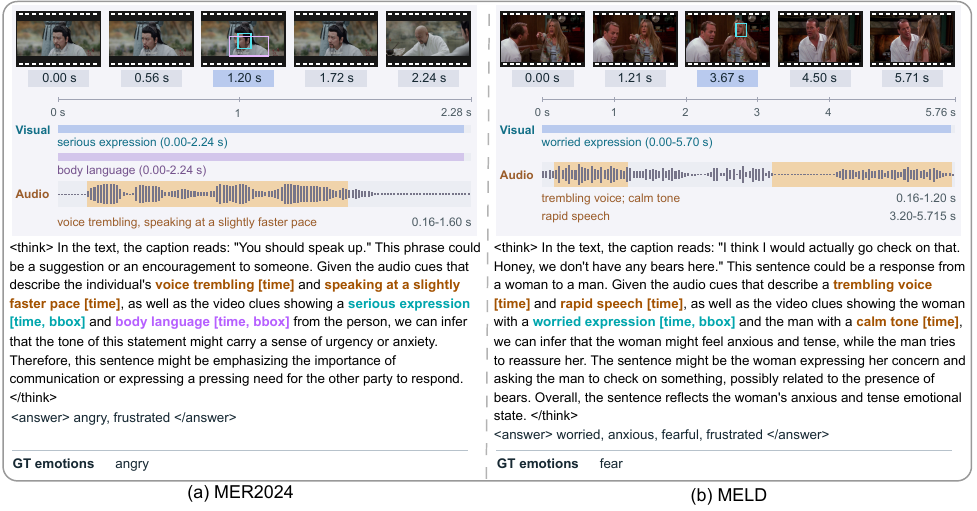}
\caption{Basic emotion recognition examples from MER2024 and MELD.}
\label{fig:app-case-basic}
  \par
  \vskip 0pt plus 1fil
}
\end{figure*}

\begin{figure*}[!t]
\centering
\includegraphics[width=\textwidth]{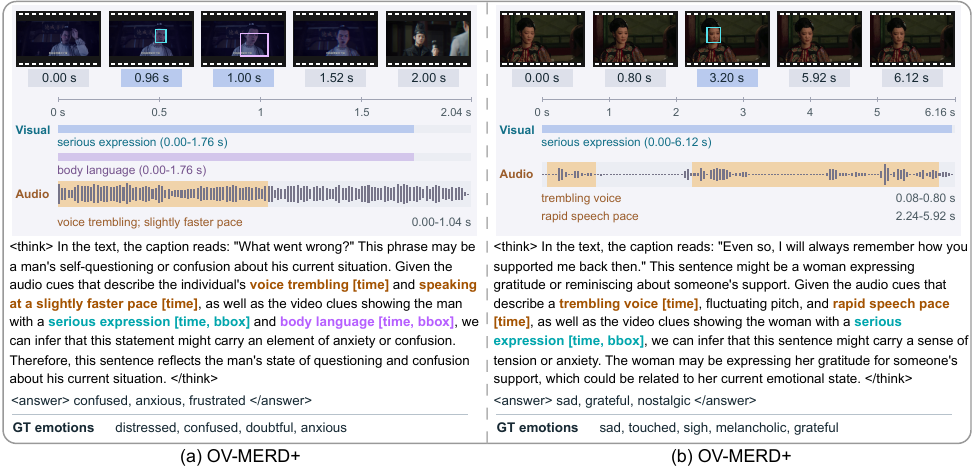}
\caption{Fine-grained emotion recognition examples from OV-MERD+.}
\label{fig:app-case-finegrained}
\end{figure*}

Fig.~\ref{fig:app-case-sentiment}, Fig.~\ref{fig:app-case-basic}, and Fig.~\ref{fig:app-case-finegrained} present examples from sentiment analysis, basic emotion recognition, and fine-grained emotion recognition. Each visualization connects visual regions and acoustic intervals to the accompanying rationale and predicted labels, with reference labels shown for comparison. These examples make the relationship between emotion primitives and emotion interpretation directly inspectable.

\noindent\textbf{Sentiment analysis.}
Fig.~\ref{fig:app-case-sentiment} illustrates why an acoustic cue should be interpreted together with its visual and utterance context. A trembling voice appears in both examples, although their reference sentiments differ. In the CMU-MOSEI example, smiling and laughter accompany the positive prediction of excitement and happiness. In the SIMS example, a sad expression and an utterance describing distress accompany negative emotion predictions. The contrast shows that identifying a vocal characteristic alone does not determine sentiment and its interpretation depends on the other available cues. Localized primitives expose these complementary observations.

\noindent\textbf{Basic emotion recognition.}
Fig.~\ref{fig:app-case-basic} highlights both complementary cues and speaker-specific interpretation. In the MER2024 example, a serious expression and urgent vocal delivery accompany an anger prediction that includes the reference category. In the MELD example, the rationale distinguishes the woman's worried expression and trembling voice from the man's calm tone, and its predicted label set includes fear. The latter case illustrates the need to associate cues with the relevant person in a dialogue: observations from different speakers can carry different affective information. Spatial regions and temporal intervals provide explicit references for inspecting these associations.

\noindent\textbf{Fine-grained emotion recognition.}
The examples in Fig.~\ref{fig:app-case-finegrained} illustrate how multiple cues support coexisting emotional interpretations. In  Fig.~\ref{fig:app-case-finegrained} (a), a serious expression, body behavior, and trembling, faster speech accompany predictions of confusion and anxiety, both of which appear in the reference labels.  Fig.~\ref{fig:app-case-finegrained} (b) combines sadness and gratitude in its prediction, reflecting the mixed affect conveyed by the woman's expression, vocal delivery, and recollection of past support. The temporal annotations also distinguish brief acoustic events from expressions sustained over longer intervals. Such differences motivate representing each primitive separately before interpreting the cues together.

\section{LLM Usage Statement}

Generative AI tools were used in this work in two main capacities: (1) for language editing and presentation support in the writing of this manuscript, and (2) as an integral part of the research methodology. OpenAI's GPT-5.6 Sol and GPT-6 Sol (ChatGPT) were used to assist with manuscript writing and code implementation. In the research workflow, Qwen3-VL helped refine temporal intervals for body-action cues during data construction. Human experts verified and corrected the resulting annotations. We benchmarked commercial multimodal models, including Qwen3.8-Omni-Flash, Qwen3.5-Omni-Plus, Gemini-3.8-Flash, and Gemini-4-Argon, alongside open-source baselines. The authors reviewed and verified all AI-generated content, checked technical statements against the implemented method and reported experiments, and take full responsibility for the final content, including any remaining errors.

\end{document}